\documentclass{aa}
\usepackage{graphicx}
\usepackage{amsmath}
\usepackage{natbib}
\usepackage{booktabs}
\usepackage{array}
\usepackage{url}
\IfFileExists{orcidlink.sty}{\usepackage{orcidlink}\hypersetup{hidelinks}}{\providecommand{\orcidlink}[1]{}}
\bibpunct{(}{)}{;}{a}{}{,}
\newcommand{\Ks}{$K_{\rm s}$}

\begin{document}

\title{KEDFS: VISTA/VIRCAM $K_{\rm s}$-band imaging\\ of the Euclid Deep Field South -- Data Release 1}
\titlerunning{KEDFS DR1}
\authorrunning{M. Pannella et al.}
\author{M.~Pannella\inst{1,2}\orcidlink{0000-0003-3738-3976} \and M.~Nonino\inst{1}\orcidlink{0000-0001-6342-9662}\thanks{We dedicate this paper to the memory of our friend Mario Nonino. KEDFS was his survey: he conceived it and led the proposal and the programme as principal investigator, and the images released here are reduced with the pipeline that he developed over more than a decade. Mario had a unique experience in planning surveys, carrying them out and turning their data into scientific products that the community, as a whole and his smaller one here in Trieste, could rely on. Because of this he was a world-recognised leader and a safe anchor whenever it came down to dealing with nasty data. He did not see this release; we have tried to complete it with the care that he always put into his data analysis, hoping only to come close to what he would have achieved. We miss the scientist and we miss the friend. Mandi Mario.} \and A.~Saro\inst{1,2,3,4}\orcidlink{0000-0002-9288-862X} \and V.~Strazzullo\inst{1,2}\orcidlink{0000-0001-7975-2894} \and P.~Rosati\inst{5}\orcidlink{0000-0002-6813-0632} \and P.~Tozzi\inst{6}\orcidlink{0000-0003-3096-9966} \and M.~Girardi\inst{3,1}\orcidlink{0000-0003-1861-1865}}
\institute{INAF -- Osservatorio Astronomico di Trieste, Via G. B. Tiepolo 11, 34143 Trieste, Italy
\and IFPU -- Institute for Fundamental Physics of the Universe, Via Beirut 2, 34014 Trieste, Italy
\and Dipartimento di Fisica, Sezione di Astronomia, Universit\`a degli Studi di Trieste, Via G. B. Tiepolo 11, 34143 Trieste, Italy
\and INFN -- Sezione di Trieste, Via Valerio 2, 34127 Trieste, Italy
\and Dipartimento di Fisica e Scienze della Terra, Universit\`a degli Studi di Ferrara, Via Saragat 1, 44122 Ferrara, Italy
\and INAF -- Osservatorio Astrofisico di Arcetri, Largo E. Fermi 5, 50125 Firenze, Italy}
\date{Received ; accepted }

\abstract{The Euclid Deep Fields are observed in the optical (VIS) and in the near-infrared bands $Y$, $J$ and $H$ of NISP. Ground-based \Ks\ imaging adds the 2.2\,$\mu$m information needed for photometric redshifts,  stellar masses and a broad spectral classification based on rest-frame colours of galaxies at $z\gtrsim1$.}
{We describe the first data release (DR1) of the \Ks-band imaging of the Euclid Deep Field South (KEDFS), an ESO VISTA Large programme (106.21LU.001).}
{The 15 VISTA/VIRCAM tiles are reduced with a Python pipeline, calibrated on the VISTA Hemisphere Survey (VHS) DR5 point sources and delivered through the ESO Phase~3 archive with weight, exposure-count, exposure-time and flag maps. SExtractor catalogues are delivered as one merged catalogue and one source list per tile, with uncertainties scaled for the correlated noise.}
{KEDFS DR1 covers 24.5\,deg$^2$ of unique sky (20.3\,deg$^2$ free of flagged regions) with a median 5$\sigma$ depth of 23.26\,AB in 2\arcsec\ apertures and a median point-source FWHM of 0.89\arcsec. The zero points are tied to VHS to better than 0.002\,mag per tile, and adjacent tiles differ by 0.0095\,mag rms in their overlapping regions, for a total zero-point uncertainty of 0.022\,mag. The image astrometry follows Gaia DR3 with an rms scatter of 5.0\,mas. The merged catalogue has 2.99 million sources, 2.51 million in the clean sample, with galaxy counts that are 80\% and 50\% complete relative to COSMOS2020 at $K_{\rm s}=22.61$ and 23.47.}
{KEDFS DR1 provides a homogeneous \Ks-band coverage of the whole EDFS and allows a near-infrared selection of galaxies, down to stellar masses of about $10^{10}\,M_\odot$ at $z\simeq1$, in a wide range of environments at low to intermediate redshift.}
\keywords{surveys -- catalogs -- infrared: galaxies -- techniques: image processing}
\maketitle

\section{Introduction}
\label{sec:intro}
The \textit{Euclid} mission \citep{mellier2025} images the extragalactic sky in one broad optical band (VIS) and in three near-infrared bands ($Y$, $J$, $H$) with NISP. In addition to the Wide Survey, \textit{Euclid} observes three Deep Fields that will reach well beyond the Wide Survey depth \citep{scaramella2022}. The Euclid Deep Field South (EDFS) lies at about $\alpha = 56^\circ$--$66^\circ$, $\delta = -51^\circ$ to $-45^\circ$, in the southern hemisphere and is therefore accessible to the ESO facilities.

Ground-based \Ks\ photometry extends the wavelength baseline to 2.2\,$\mu$m, which helps in three ways: it constrains the spectral energy distribution redward of the $H$ band, and thus brackets the Balmer and 4000\,\AA\ breaks where they fall in the $H$ band, at $z\simeq3$--4; it samples the rest-frame optical to near-infrared stellar continuum of high-redshift galaxies, which constrains their stellar masses and allows a broad spectral classification with rest-frame colours \citep[UVJ-like;][]{williams2009} already at $z\gtrsim1$; and it provides an independent near-infrared detection band for photometric-redshift and clustering work.

Before this programme, the \Ks\ coverage of the EDFS was shallow or partial. The VISTA Hemisphere Survey \citep[VHS;][]{mcmahon2013} covers the whole southern sky, including the EDFS, to a median 5$\sigma$ point-source depth of $K_{\rm s}=20.3$ in the area that it shares with the Dark Energy Survey, where the EDFS lies\footnote{VHS DR5 release description, \url{https://www.eso.org/rm/api/v1/public/releaseDescriptions/144}}; it is about 3\,mag shallower than KEDFS and is used here as the photometric reference. The VISTA Extragalactic Infrared Legacy Survey \citep[VEILS, programme 198.A-2005;][]{honig2017} observed only a part of the field: its EDFS component (2813 \Ks\ frames of 80\,s, 62.5\,h, taken between 2020 December and 2021 March in two tile-sized areas) covers about 3.5\,deg$^2$, i.e.\ 14\% of the area of KEDFS, with a median raw integration time of 10.7\,h per pixel (union of the 16-detector footprints of the archived frames). No stack of this component has been released: the VEILS releases contain its three main fields, with a 5$\sigma$ limit of $K_{\rm s}\simeq22.3$ in the single-epoch stacks\footnote{VEILS DR2 release description, \url{https://www.eso.org/rm/api/v1/public/releaseDescriptions/213}}. For the same data quality, the integration time of the EDFS component would give a depth 0.4--0.5\,mag fainter than that of KEDFS over its area. At longer wavelengths the field is covered at 3.6 and 4.5\,$\mu$m by the \textit{Spitzer}/IRAC mosaics of the Cosmic Dawn Survey \citep{moneti2022,mcpartland2025}.

Ultra-deep near-infrared surveys of small fields set the depth frontier. The GOODS-South ISAAC deep field \citep{retzlaff2010} reaches a 5$\sigma$ depth of about 24.4\,AB \Ks\ for point sources; the Hawk-I UDS and GOODS Survey \citep[HUGS;][]{fontana2014} reaches a 1$\sigma$ limit of about 28.0\,AB per square arcsecond in its deepest region and measures its \Ks\ number counts over 340.58\,arcmin$^2$ (about 0.09\,deg$^2$); the first data release of UltraVISTA \citep{mccracken2012} reaches 5$\sigma$ depths of about 24\,AB in $J$, $H$ and \Ks\ in 2\arcsec\ apertures in the COSMOS field. Such data are essential for the faint, high-redshift galaxy population, but a field of this size samples a limited volume at low and intermediate redshift and therefore a limited range of environments. KEDFS is not as deep: its median 5$\sigma$ depth in 2\arcsec\ apertures is 23.26\,AB, and its counts are 80\% complete relative to COSMOS2020 at $K_{\rm s}=22.61$. It covers, however, 24.5\,deg$^2$ in one contiguous field, about 260 times the area of the HUGS counts. With a single, homogeneous near-infrared selection over this area, and together with the \textit{Euclid} Deep Field data of the same field, KEDFS is ideally placed for a comparison of galaxies in the field, in groups and clusters and in the large-scale structure at low to intermediate redshift.

KEDFS is the ESO Large programme 106.21LU.001 (``KEDFS: Ks band observations of the Euclid Deep Field South'', principal investigator M.~Nonino). It observed the EDFS with the VISTA telescope \citep{sutherland2015} and its near-infrared camera VIRCAM \citep{dalton2006} in 15 contiguous tiles. The present release covers the whole survey with a reduction aimed at compact sources and photometric catalogues. This paper describes the first data release (DR1) and is structured as follows: the survey strategy (Sect.~\ref{sec:obs}), the data acquisition and reduction (Sect.~\ref{sec:reduction}), the validation of the photometry (Sect.~\ref{sec:quality}), the data release with its images, catalogues, known limitations and access (Sect.~\ref{sec:release}), the galaxy number counts (Sect.~\ref{sec:counts}) and a summary (Sect.~\ref{sec:summary}). Magnitudes are in the AB system unless stated otherwise.
\section{Survey strategy}
\label{sec:obs}
KEDFS observes the Euclid Deep Field South with the same instrument and filter over the whole field, as one contiguous mosaic of 15 VIRCAM tiles, so that every part of the field has a comparable integration time (Table~\ref{tab:tiles}). This section describes the layout of the tiles, the observing blocks and the selection of the executions that are combined.

\subsection{Field and tile layout}
\label{sec:layout}
\begin{figure*}[!t]
\centering
\includegraphics[width=\textwidth]{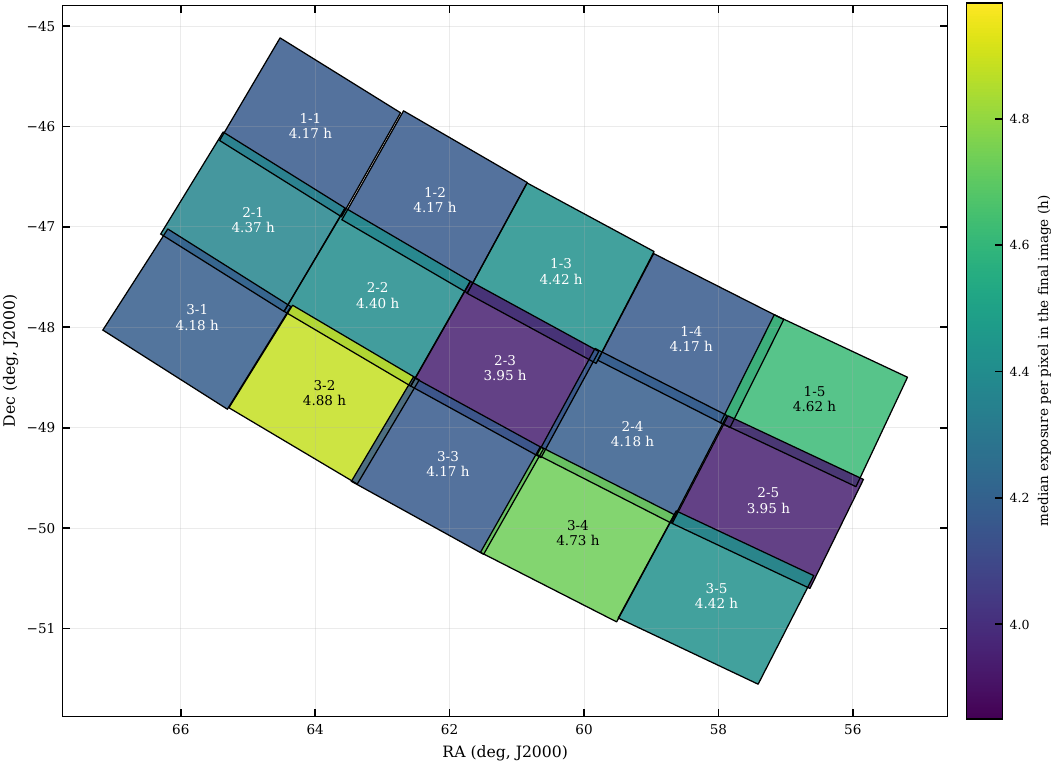}
\caption{Footprint of the 15 KEDFS DR1 tiles inside the release trim. The colour and the second line of each label give the median exposure time per pixel of the released image of the tile (\texttt{EXPTIME}; Sect.~\ref{sec:obstab} and Table~\ref{tab:tiles}). North is up and east is to the left.}
\label{fig:foot}
\end{figure*}

The field is covered by a grid of $3\times5$ VIRCAM tiles, identified as \texttt{1\_1} to \texttt{3\_5} (the first digit counts rows from north, the second columns from east). VIRCAM has 16 detectors of $2048\times2048$ pixels with a scale of 0.34\arcsec\ per pixel. Each tile is a filled area of sky of $1.50^\circ\times1.22^\circ$, rotated by $26^\circ$ to $32^\circ$ with respect to the equatorial grid; the tile centres lie at $\alpha = 56.6^\circ$--$65.8^\circ$ and $\delta = -50.7^\circ$ to $-46.0^\circ$. The tiles are resampled on a 0.2\arcsec\ pixel grid of $27000\times22000$ to $27000\times23000$ pixels. Adjacent tiles overlap by about 7\arcmin\ in the north--south direction; in the east--west direction they only abut or overlap marginally (Fig.~\ref{fig:foot}).

\subsection{Observing blocks, dither pattern and observing period}
\label{sec:oblayout}
The observations were organised in observing blocks (OBs). One OB is a template of 42 frames, each of 60\,s (DIT of 10\,s times 6 integrations), in a jitter and offset sequence that fills the gaps between detectors and yields 2520\,s of exposure for every OB. Each tile consists of 18 OBs. The observations took place between 2020 December 19 and 2022 November 7 on 17 to 23 nights per tile.

\subsection{Selection of observing blocks}
\label{sec:obsel}
Some OBs were executed more than once; the executions were compared in seeing and effective depth, and executions that were more than 0.5\,mag shallower than the best one, or that had poor seeing, were not used. In three tiles one OB was removed altogether, so that they combine 17 OB stacks instead of 18: OB 2876543 of tile \texttt{2\_3} (vertical bands in its stack; excluded from the start of the reduction of that tile), and OB 2876736 of \texttt{2\_4} and OB 2876739 of \texttt{2\_5} (readout glitch on all 16 detectors; Sect.~\ref{sec:issues}).

\subsection{Summary of the observations by tile}
\label{sec:obstab}
Table~\ref{tab:tiles} lists, for each tile, the centre, the number of nights and of OB stacks that enter DR1, the number of frames combined into the image, the number of frames collected, the median exposure time per pixel of the final image, the median FWHM of point sources and the 5$\sigma$ depth in 2\arcsec\ apertures (measured in Sect.~\ref{sec:depth}); the properties of the stacks (zero points, areas, source counts) are in Table~\ref{tab:tiles2}.

The exposure time $t_{\rm exp}$ of a tile is the median over its pixels of the exposure-time map of the released image (header keyword \texttt{EXPTIME}); it counts only the frames that are combined, after the selection of OBs and frames (Appendix~\ref{app:texp}).

\begin{table*}
\caption{KEDFS observations and image properties by tile. RA, Dec: tile centre (J2000, deg, from the coadd WCS). Nights: number of nights on which the data of the tile were taken (from the dates of the archive frames); OB: number of OB stacks averaged (\texttt{NOBSTACK}); Coll.: science frames collected for the tile (ESO archive, 60\,s each, without 69 frames of aborted templates); Frames: frames that are combined in the released image (\texttt{NCOMBINE}); $t_{\rm exp}$: median exposure time per pixel of the released image (\texttt{EXPTIME}; Sect.~\ref{sec:obstab}); FWHM: median FWHM of clean point sources; $m_{5\sigma}$: 5$\sigma$ limiting magnitude in a 2\arcsec\ aperture (\texttt{ABMAGLIM}, Sect.~\ref{sec:depth}).}
\label{tab:tiles}
\centering\footnotesize
\begin{tabular}{lrrrrrrcccc}
\toprule
Tile & RA & Dec & Nights & OB & Coll. & Frames & $t_{\rm exp}$ (h) & FWHM (\arcsec) & $m_{5\sigma}$ (AB) \\
\midrule
1\_1 & 64.083 & $-46.006$ & 18 & 18 & 756 & 754 & 4.17 & 0.924 & 23.24 \\
1\_2 & 62.228 & $-46.749$ & 18 & 18 & 756 & 754 & 4.17 & 0.894 & 23.30 \\
1\_3 & 60.354 & $-47.459$ & 18 & 18 & 798 & 798 & 4.42 & 0.897 & 23.29 \\
1\_4 & 58.417 & $-48.130$ & 18 & 18 & 756 & 755 & 4.17 & 0.877 & 23.25 \\
1\_5 & 56.583 & $-48.729$ & 23 & 18 & 1132 & 836 & 4.62 & 0.884 & 23.24 \\
2\_1 & 64.935 & $-46.945$ & 20 & 18 & 868 & 789 & 4.37 & 0.877 & 23.23 \\
2\_2 & 63.083 & $-47.696$ & 19 & 18 & 840 & 797 & 4.40 & 0.865 & 23.28 \\
2\_3 & 61.187 & $-48.417$ & 18 & 17 & 756 & 713 & 3.95 & 0.878 & 23.23 \\
2\_4 & 59.291 & $-49.078$ & 19 & 17 & 798 & 756 & 4.18 & 0.888 & 23.27 \\
2\_5 & 57.270 & $-49.739$ & 18 & 17 & 756 & 714 & 3.95 & 0.894 & 23.24 \\
3\_1 & 65.768 & $-47.915$ & 18 & 18 & 756 & 756 & 4.18 & 0.940 & 23.25 \\
3\_2 & 63.875 & $-48.667$ & 20 & 18 & 924 & 882 & 4.88 & 0.907 & 23.30 \\
3\_3 & 62.038 & $-49.376$ & 17 & 18 & 756 & 755 & 4.17 & 0.893 & 23.26 \\
3\_4 & 60.104 & $-50.059$ & 22 & 18 & 906 & 863 & 4.73 & 0.905 & 23.31 \\
3\_5 & 58.042 & $-50.689$ & 19 & 18 & 798 & 798 & 4.42 & 0.902 & 23.27 \\
\midrule
Sum / median & & & 17--23 & 267 & 12\,356 & 11\,720 & 4.18 & 0.894 & 23.26 \\
\bottomrule
\end{tabular}
\end{table*}
\section{Data acquisition and reduction}
\label{sec:reduction}

\subsection{Observations}
\label{sec:rawdata}
The data are VIRCAM \Ks\ frames of 60\,s taken in the OBs of Sect.~\ref{sec:oblayout}. The ESO archive holds 12\,425 science frames of the programme (270 OBs, 207\,h); 69 frames of aborted templates were excluded (12\,356 frames), and 636 further frames were not combined (rejected repeated executions, the 126 frames of the three OBs above, and single frames flagged by the glitch and noise checks). DR1 therefore combines 11\,720 frames (header keyword \texttt{NCOMBINE}) in 267 OB stacks, 195\,h of frames in total. Since a pixel is covered by about one third of the frames of its tile (Appendix~\ref{app:texp}), the median exposure time per pixel of the final images (\texttt{EXPTIME}, which counts only the combined frames) is between 3.95 and 4.88\,h among the tiles (Table~\ref{tab:tiles}).

\subsection{Data reduction}
\label{sec:pipeline}
The reduction follows the VIRCAM-specific branch of the custom pipeline of the programme PI, M.~Nonino, written in Julia; it extends the reduction of \citet{nonino2009} and is the pipeline also used for the ESO Public Survey GCAV \citep[Galaxy Clusters At Vircam, programme 198.A-2008; see the release description by][]{gcav}. The calibration steps (linearity, dark and twilight-flat correction, static masks, object-masked sky subtraction, destriping, astrometry against \textit{Gaia} with proper motions, stacking with a modified SWarp~2.19.1) are the same as used here. The recipe was ported to a Python pipeline and completed with the steps required for the production of 15 tiles. The steps run for each tile are: pre-reduction, background subtraction and astrometric solution, summarised in Sect.~\ref{sec:redsum} and described in Appendix~\ref{app:red}, followed by weight maps, coaddition and photometric calibration.

\subsubsection{Pre-reduction, background subtraction and astrometry}
\label{sec:redsum}
The raw frames are corrected for detector non-linearity, dark-subtracted and flat-fielded with twilight flats; frames and OBs affected by readout glitches or by anomalous detector noise are rejected (Sect.~\ref{sec:obsel}). The sky is subtracted from each frame and detector in two passes: the second uses the 26 neighbouring frames with the sources masked (the segmentation of a first stack and a rule-based mask of bright stars and large galaxies) and is followed by the subtraction of the median of every detector row and of a wavelet residual background on scales larger than 43\arcsec; no background is subtracted in the stacking. A column pattern of detector~4 is corrected in all tiles. The astrometry of each frame is solved with SCAMP against Gaia DR3 at the epoch of the observations. The image positions of 50\,745 stars follow Gaia DR3 with an rms scatter of 5.0\,mas (geometric mean of the two axes), except in the area covered by detectors 13 and 14 (13\% of each tile), which is offset in declination by $-12$ to $-17$\,mas ($-24$ and $-30$\,mas in tiles \texttt{1\_1} and \texttt{1\_2}); the offset is corrected in the catalogue positions, not in the images (Sect.~\ref{sec:issues}).

\subsubsection{Weight maps and correlated noise}
\label{sec:noise}
The DR1 weight map of a tile (Sect.~\ref{sec:dr1}) is the inverse variance of the background noise of the pixels, in the units of the image. The pixels of the stacks are correlated, so the noise within an aperture exceeds the sum of the pixel variances. We define $F(d)$ as the ratio of the measured noise of empty apertures of diameter $d$ to the noise predicted from the DR1 weight map, and $K(d)$ as the ratio of the same measured noise to the SExtractor error \texttt{FLUXERR\_APER} of faint sources ($24<\texttt{MAG\_APER}<26$). For apertures of 1, 1.5, 2, 3, 4 and 6\arcsec\ in diameter $F=2.23$, 2.46, 2.60, 2.81, 2.96 and 3.21 (tile ranges 2.20--2.30 at 1\arcsec\ and 3.15--3.39 at 6\arcsec) and $K=2.50$, 2.88, 3.10, 3.32, 3.52 and 3.82. At 2\arcsec\ the weight maps underestimate the noise by $F=2.60$ (2.56--2.70 among tiles) and the SExtractor errors by $K=3.10$; the weight map alone would give a depth of 24.30 instead of 23.26. $F$ is stable to 1.5\% between tiles and to about 4\% within a tile. The weight maps are not rescaled: they remain the inverse variance of the pixels, and a user who builds errors from them must multiply by $F(d)$. The factors $F(2\arcsec)$ and $F(3\arcsec)$ are the header keywords \texttt{NOISEF2} and \texttt{NOISEF3} of every image and source list, and the six values of $K(d)$ are \texttt{NOISEK1}, \texttt{NOISEK15}, \texttt{NOISEK2}, \ldots, \texttt{NOISEK6} in the source-list headers (\texttt{NK2\_<t>}, \texttt{NK3\_<t>} for the 15 tiles in the catalogue header). The columns \texttt{MAGERR\_APER\_}$d$\texttt{\_SC} and \texttt{FLUXERR\_APER\_}$d$\texttt{\_SC} are the SExtractor errors times $K(d)$ of the tile, next to the original errors. Since $K$ was measured on faint, sky-dominated sources, the scaled magnitude error over-estimates the error at $S/N>10$, where the repeatability floor of 0.013\,mag dominates; \texttt{MAGERR\_AUTO} and the isophotal errors are not scaled.

\subsubsection{Coaddition}
\label{sec:coadd}
The frames are stacked with SWarp \citep{bertin2002} in two levels. In the first level the frames of each detector in an OB are resampled (bilinear interpolation) and stacked with the modified SWarp~2.19.1 of the recipe (its \texttt{SIGWEIGHTED} combination: the inverse-variance weighted mean of the values within 5$\sigma$ of the median, with $\sigma$ from the median absolute deviation); in the second level the 16 detector stacks of the OB are placed on the tile grid with SWarp~2.38.0 (\texttt{CLIPPED} combination, a weighted mean with clipping of the outliers, with its default parameters). The tile image is the equal-weight mean of the OB stacks, and the number of OB stacks that contribute to each pixel is recorded (it defines bit 16 of the flag map and the catalogue column \texttt{NOBS}).

\par\noindent\textit{Trim, flux unit and ancillary maps.}\label{sec:dr1} The DR1 products are made from the accepted tile stacks in four steps. (1) The image is trimmed: the 200 outermost pixels (40\arcsec) of every side and the 500 outermost pixels of the left edge are set to undefined (NaN), because the stack is noisy and biased there; the pixel grid is left unchanged. (2) The image is rescaled to a common flux unit of 10\,nJy per ADU, i.e.\ an AB zero point of 28.9 ($m_{\rm AB} = 28.9 - 2.5\log_{10}f$); the original MAGZERO is kept in the header (\texttt{MAGZORIG}). (3) The weight map of Sect.~\ref{sec:noise} is added, in the flux unit of the rescaled image; it is not rescaled for the correlated noise. (4) A map of the number of exposures per pixel (\texttt{nexp}), a map of the exposure time per pixel in seconds, and a bit-mask flag map are added. The \texttt{nexp} map counts, for each pixel, the combined 60\,s frames that cover it with a valid detector pixel: each frame is projected onto the tile grid with its astrometric solution and its detector weight map, in which the bad pixels have zero weight. The exposure map is the \texttt{nexp} map (a median of 237 to 293 frames among the tiles) times 60\,s, and the header keyword \texttt{EXPTIME} is the median of its non-zero pixels, hence the exposure of the final image after the selection of OBs and frames; the pixels rejected in single frames by the clipping of the stacks are not tracked. The flag bits are 1 border (trim), 2 bright-star shapes, 4 negative bowl around a bright star (Sect.~\ref{sec:issues}), 8 hand-drawn region (IC\,2000), 16 coverage below half of the modal number of OB stacks, and 32 no data. The image headers carry the correlated-noise factors \texttt{NOISEF2} and \texttt{NOISEF3} (Sect.~\ref{sec:noise}) and \texttt{ASTCORR}\,=\,\texttt{F}, which states that the WCS is not corrected for the offset of detectors 13 and 14 (Appendix~\ref{sec:astrom}). The packaging for the ESO Phase~3 archive is described in Sect.~\ref{sec:access}; the image data are identical to those on which the catalogues of Sect.~\ref{sec:cat} and the tests of Sect.~\ref{sec:quality} were made.

\subsubsection{Photometric calibration}
\label{sec:phot}
Relative zero points are derived per detector and per frame. The reduced frames are also corrected with a global per-detector illumination (star-flat) map, fitted on isolated VHS and Gaia stars. The map removes a response deficit of the twilight flats within a few hundred pixels of some detector borders, up to 0.1--0.2\,mag in the first $\sim$120 rows of detector~4 and a few per cent at other borders.

The absolute zero point of each tile is set on point sources of VHS DR5 \citep{mcmahon2013}, whose catalogues are produced by the CASU pipeline \citep{irwin2004}. The VHS aperture magnitude \texttt{Ksap3} is converted to AB with $K_{\rm s,AB} = K_{\rm s,Vega} + 1.827$ in the VISTA photometric system \citep{gonzalez2018}, and the tile photometry is a 2\arcsec\ aperture corrected to 6\arcsec\ with the stellar curve of growth. Between 1660 and 2372 stars per tile define the zero point, which is measured on the stacks before the release; the rms of the individual stars is 0.025 to 0.030\,mag and MAGZERO is between 30.431 and 30.461 (Table~\ref{tab:tiles2}). No colour term is applied. A check against 2MASS \citep{skrutskie2006} is described in Sect.~\ref{sec:photq}.
\section{Validation and tests of the photometry}
\label{sec:quality}
The tests below were made on the DR1 images and on the catalogue extracted from them (Sect.~\ref{sec:cat}), with the star selection of Sect.~\ref{sec:sg}. The astrometric accuracy is given in Appendix~\ref{sec:astrom}, the depth and image quality in Sect.~\ref{sec:depth}, and the counts and the completeness in Sect.~\ref{sec:counts}. Appendix~\ref{sec:nasim} compares DR1 with the images of two regions of the field reduced independently from the same frames with NASIM \citep{saremi2025}.

\subsection{Overlapping areas}
\label{sec:overlap}
\par\noindent\textit{Tile-to-tile consistency.} North--south neighbours overlap by 0.11--0.13\,deg$^2$ inside both trims, and four east--west pairs overlap marginally, which gives 14 pairs with more than 0.01\,deg$^2$. The offsets of the 14 pairs, measured on stars at $K_{\rm s}=16$--21, have a mean of $-0.005$\,mag, an rms of 0.0095\,mag and a maximum of 0.022\,mag (Fig.~\ref{fig:selphot}d); the anchoring on VHS alone would predict an rms below 0.003\,mag. We therefore quote 0.0095\,mag as the tile-to-tile zero-point consistency. East--west neighbours that only abut have no direct relative calibration.

\par\noindent\textit{Repeatability.} The empirical magnitude scatter of stars in the overlaps has a floor of about 0.013\,mag at $K_{\rm s}\sim17$--18, which contains the calibration offsets and the noisier edges, and rises to 0.051 and 0.110\,mag at 21.25 and 22.25. The SExtractor errors must be multiplied by 2.4--2.6 at $K_{\rm s}=21$--22.5 to match this scatter; the factor $K=3.10$ of the empty-aperture test (Sect.~\ref{sec:noise}) is larger because it is measured on fainter, sky-dominated sources.

\subsection{External data sets: VHS and 2MASS}
\label{sec:photq}
\par\noindent\textit{Absolute photometry.} We compare the catalogue photometry (2\arcsec\ aperture with the curve of growth) of clean stars with VHS DR5 stars at VHS AB $=15.5$--19.0 (28\,681 stars, 1629--2261 per tile). The tile medians of ours$-$VHS are between $-0.0018$ and $+0.0018$\,mag, and the per-star scatter (NMAD) is 0.024--0.029\,mag including the VHS errors (Fig.~\ref{fig:selphot}c). Within a tile the medians in cells of 8\arcmin\ scatter by 0.013--0.019\,mag. A plane fitted to the residuals of each tile (3$\sigma$ clipping, bootstrap errors) changes by 0.002--0.032\,mag across the tile (median 0.016\,mag, at most 0.022\,mag per degree), significantly in most tiles (median 6$\sigma$) and in the same way for the stars with a VHS error below 0.02\,mag. These gradients are not seen in our own data: the offsets that they predict for the 14 overlaps between our tiles (Sect.~\ref{sec:overlap}) are not correlated with the measured ones (correlation coefficient 0.1), so that they come mostly from the VHS reference and not from our images.

\par\noindent\textit{Trend with magnitude and bright end.} The residual against VHS is not flat with magnitude: it is $+0.004$ to $+0.005$\,mag at VHS AB\,$=15.5$--17 and falls to $-0.015$\,mag at 18.5--19, a decline that vanishes for the VHS stars with errors below 0.02\,mag and is attributed to the VHS photometry (Fig.~\ref{fig:selphot}c). Our magnitudes are fainter than those of VHS for sources brighter than AB\,$\simeq14.8$ because of saturation and non-linearity, and the photometry of sources brighter than AB\,$\simeq15$ is not reliable. These tests and the comparisons with 2MASS and with the Gaia colours are detailed in Appendix~\ref{app:phot}.

\par\noindent\textit{Zero-point uncertainty.} The total uncertainty of the photometric zero point, stored in the header keyword \texttt{PHOTZPER}, is 0.022\,mag. It is the quadratic sum of the 0.0095\,mag of tile-to-tile consistency measured above and of 0.02\,mag for the precision of VISTA photometry, which \citet{gonzalez2018} find to be better than 2\% in $Y$, $J$, $H$ and \Ks\ for stacked pawprints. The 0.02\,mag is an upper bound on a precision and not a measurement of the uncertainty of the VHS \texttt{Ksap3} magnitudes that define our zero point, so the sum is conservative and not a rigorous absolute uncertainty.
\section{Data release}
\label{sec:release}
DR1 consists of one science image per tile with its weight, exposure-time, exposure-count and flag maps, one source list per tile and one merged EDFS field catalogue (Sect.~\ref{sec:access}). The images are described in Sect.~\ref{sec:images}, the catalogues in Sect.~\ref{sec:cat}, the known limitations in Sect.~\ref{sec:issues} and the access in Sect.~\ref{sec:access}.

\subsection{Images}
\label{sec:images}

\subsubsection{Coverage and appearance}
\label{sec:coverage}
\begin{figure*}
\centering
\includegraphics[width=\textwidth]{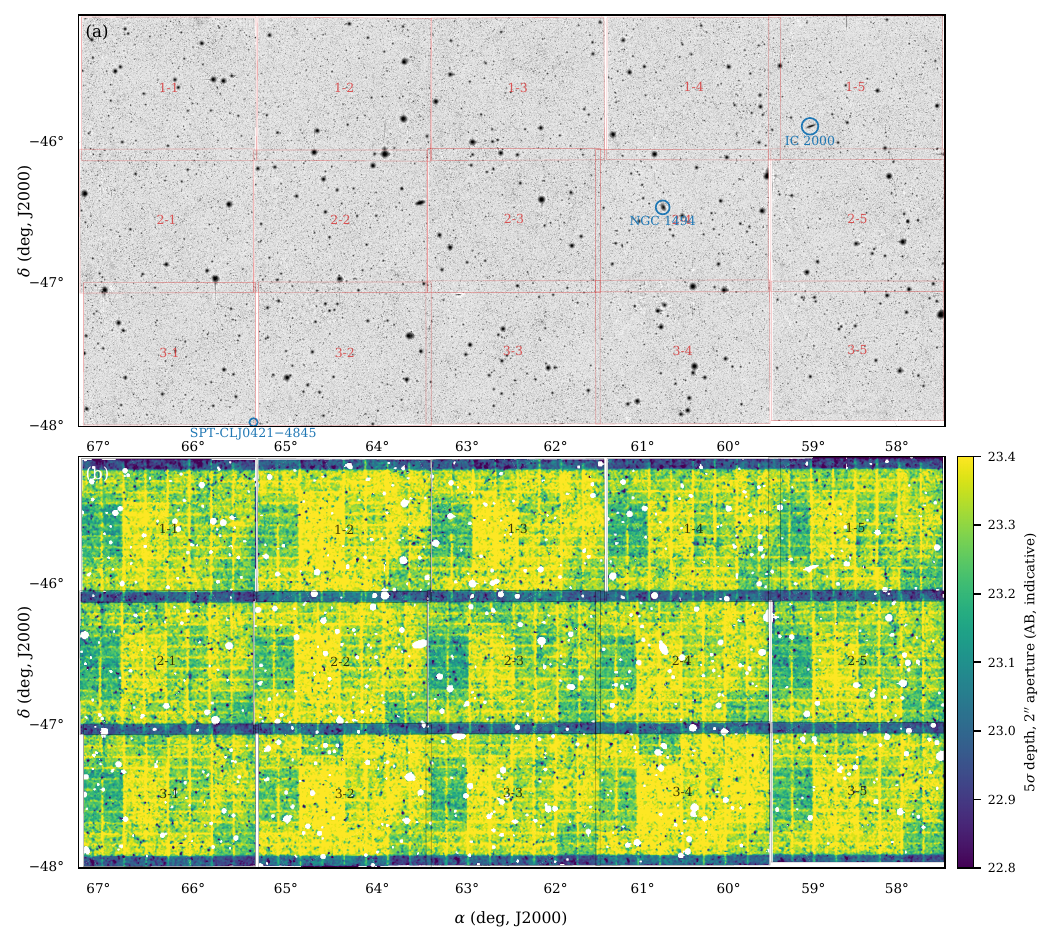}
\caption{The KEDFS DR1 field. (a) Mosaic of the 15 tiles, on the common flux scale of the release (10\,nJy per pixel, AB zero point 28.9), binned to 4\arcsec\ pixels (mean of $20\times20$ native pixels; overlaps averaged) and shown with an $\mathrm{arcsinh}(f/3\sigma)$ stretch from $-2\sigma$ to $300\sigma$; the frame has the orientation of the pixel grid of the central tile \texttt{2\_3} (rotated by $29^\circ$ with respect to the sky; the dotted lines are the RA/Dec grid). Red: outlines and names of the tiles; blue: the two objects of Fig.~\ref{fig:objects} and NGC~1494 (Appendix~\ref{sec:nasim}). (b) Indicative 5$\sigma$ depth in 2\arcsec\ apertures (AB) from the local rms of the image summed in $9\times9$-pixel (1.8\arcsec) boxes, whose area is that of a 2\arcsec\ circle within 3\%: 1.4826 times the median absolute deviation, in cells of 20\arcsec, of the sums of the boxes that touch neither a source (2$\sigma$ ellipses of the source lists, as for the empty-aperture depth of Sect.~\ref{sec:depth}) nor the core of a bright star, smoothed with a $3\times3$-cell median; in the overlaps the deeper tile is shown, and white marks cells with too few source-free boxes. The rms includes the correlated noise; on the $4'\times4'$ cells of Sect.~\ref{sec:depth} the map agrees with the empty-aperture depth to 0.02\,mag in the median (correlation 0.93). The low-coverage borders of the tiles, the pattern of the six pawprints and the lines of the detector gaps are visible; the median is 23.32 and the 5--95\% range 22.97--23.49.}
\label{fig:mosaic}
\end{figure*}

The images cover 24.52\,deg$^2$ of unique sky inside the trim (Sect.~\ref{sec:area}); the outlines of the 15 tiles are shown in Fig.~\ref{fig:foot}. Figure~\ref{fig:mosaic} shows the whole mosaic and an indicative map of its depth, which is uniform to 0.11\,mag (normalised median absolute deviation) over the field; the distribution of the depth is given in Appendix~\ref{app:depth}. Figure~\ref{fig:objects} shows six galaxy clusters of the SPT-3G catalogue of the EDFS \citep{archipley2026} in the KEDFS \Ks\ images, from $z=0.325$ to SPT-CLJ0421$-$4845 at $z=1.379$ \citep{strazzullo2019}. Table~\ref{tab:tiles2} lists the zero points, areas and source counts of the stacks.

\begin{figure*}[!t]
\centering
\includegraphics[width=\textwidth]{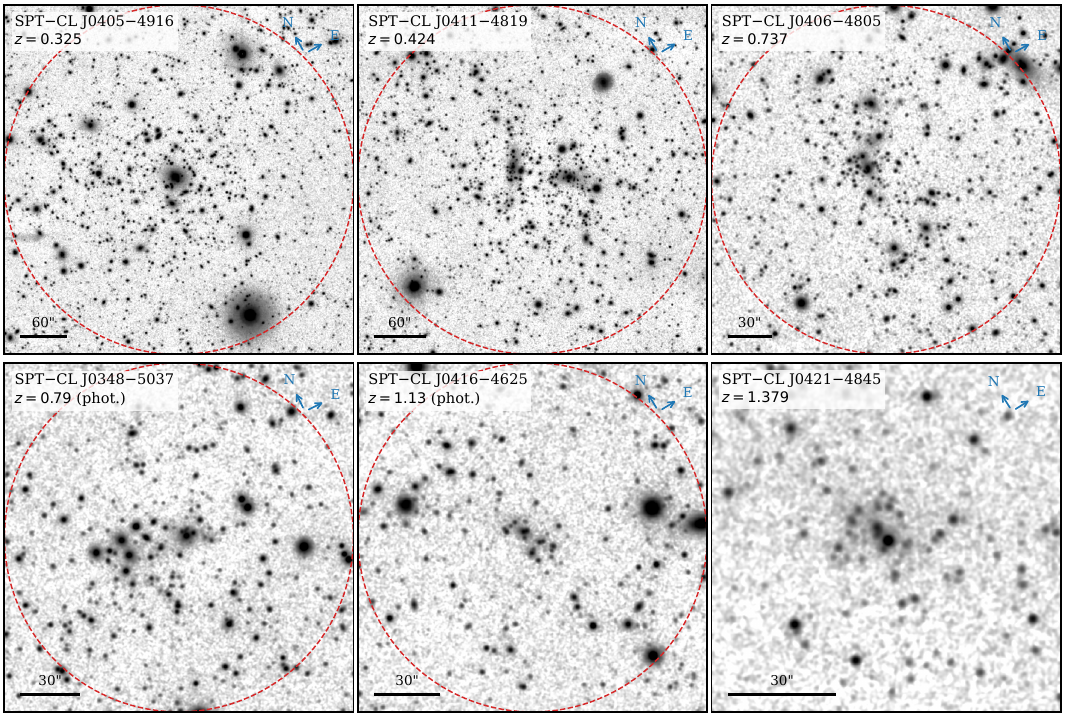}
\caption{Six SPT-3G galaxy clusters of the EDFS \citep{archipley2026} in KEDFS \Ks, in order of redshift: spectroscopic in the top row and for SPT-CLJ0421$-$4845 ($z=1.379$, \citealt{strazzullo2019}), photometric (phot.) for SPT-CLJ0348$-$5037 and SPT-CLJ0416$-$4625. Each panel is centred on the SZ position of the catalogue and is $2\,r_{500}$ wide, except that of SPT-CLJ0421$-$4845, which lies near the border of tile \texttt{3\_1} and is $1.3\,r_{500}$ (1.65\arcmin) wide to stay inside the coverage; the dashed circle is $r_{500}$ (outside the panel for SPT-CLJ0421$-$4845), from the catalogue $M_{500}$ for a flat $\Lambda$CDM cosmology with $H_0=70$\,km\,s$^{-1}$\,Mpc$^{-1}$ and $\Omega_{\rm m}=0.3$ (4.1\arcmin\ at $z=0.325$, 1.3\arcmin\ at $z=1.379$). The images are in the pixel grid of the KEDFS tiles (rotated with respect to the sky; arrows: north and east), smoothed with a Gaussian of 0.4\arcsec\ (display only), averaged in blocks of $3\times3$ (first panel) and $2\times2$ pixels (second and third panels), and shown with the same stretch, $\mathrm{arcsinh}(f/2\sigma)$ from $-1\sigma$ to $80\sigma$, with $\sigma$ the robust rms of each panel.}
\label{fig:objects}
\end{figure*}

\subsubsection{Depth and image quality}
\label{sec:depth}
The 5$\sigma$ depth is measured from random empty apertures of 2\arcsec\ diameter on source-free pixels with a clean flag map (more than 300\,000 apertures per tile and diameter), where the noise is $1.4826$ times the median absolute deviation of the aperture sums and the sources are masked with the 2$\sigma$ ellipses of the catalogue (``loose'' mask). This is the value stored in the header keyword \texttt{ABMAGLIM}, which is thus a 5$\sigma$ limit in a 2\arcsec\ aperture as measured, and not a limit converted to total flux or to the optimal-extraction convention of the ESO standard (an unresolved source measured in an aperture of 1.35 FWHM). In that convention, estimated with the conversion table of the standard and the flux outside the aperture of a Gaussian PSF of the measured FWHM, the limits would be 0.13 to 0.22\,mag deeper (median 0.19\,mag; the release description gives the values per tile); this is an upper bound, because the conversion table assumes uncorrelated noise, and estimating the noise directly in the optimal aperture gives 23.29 (23.21--23.35), 0.03\,mag deeper than \texttt{ABMAGLIM}. The limit lies between 23.228 and 23.305\,AB, with a median of 23.264 (Table~\ref{tab:tiles}); in 3\arcsec\ apertures it is 22.69 to 22.77. A stricter mask (3$\sigma$ ellipses, dilated) gives values that are 0.06--0.08\,mag deeper (23.300--23.370). The depth, measured in cells of 4\arcmin\ (Fig.~\ref{fig:mosaic}b shows the indicative map at 20\arcsec\ resolution), varies by $\pm0.1$\,mag over a tile, following the dither pattern, and a strip about 4\arcmin\ wide along the top and bottom of every tile is shallower by 0.1--0.3\,mag (Appendix~\ref{sec:density}).

The distribution of the local depth in the 6358 cells of $4'\times4'$ is described in Appendix~\ref{app:depth}: its median is 23.29, and 88\% of the cell area is deeper than 23.0 and 72\% deeper than 23.2.

The median FWHM of clean stars is 0.865 to 0.940\arcsec\ among the tiles (median 0.894\arcsec, best \texttt{2\_2}, worst \texttt{3\_1}); within a tile the cell medians (4\arcmin\ cells) span 0.83 to 1.01\arcsec. The median stellar ellipticity is 0.051--0.054. Point sources saturate at AB $= 14.5$--14.8 (header \texttt{ABMAGSAT}).

\subsection{Catalogues}
\label{sec:cat}

\subsubsection{Source extraction}
\label{sec:sex}
Sources are extracted on the DR1 images, tile by tile, with SExtractor 2.28.0 \citep{bertin1996} using the DR1 inverse-variance weight map as detection weight. The recipe is the same for all tiles: a Gaussian filter of 4\,pixel FWHM ($7\times7$ kernel), detection and analysis thresholds of 1.5$\sigma$ with a minimum of 5 connected pixels (\texttt{DETECT\_MINAREA}\,=\,5 in the runs of all 15 tiles), 32 deblending sub-thresholds with a minimum contrast of 0.005, cleaning on, and a global background estimated on a mesh of 256 pixels filtered over $3\times3$ meshes. The magnitudes are measured in Kron apertures (\texttt{MAG\_AUTO}, parameters 2.5 and 3.5), in isophotes, and in circular apertures of 1, 1.5, 2, 3, 4 and 6\arcsec\ in diameter; the half-light radii (\texttt{FLUX\_RADIUS} at 20, 50 and 90\%), the FWHM and \texttt{CLASS\_STAR} are also measured, with the stellar FWHM of each tile as input to the classifier. The per-tile runs find 3\,119\,774 detections in total. No PSF-fitting photometry is provided and no correction for spurious detections is applied at the 1.5$\sigma$ threshold. The SExtractor errors do not contain the correlated noise of the stacks; aperture errors scaled for it are added (Sect.~\ref{sec:products}). The catalogue magnitudes are observed magnitudes; the per-source $E(B-V)$ of \citet{schlegel1998} and the corresponding $A_{K_{\rm s}}$ (tile means of 0.002 to 0.004\,mag) are given as columns.

\subsubsection{Flags, clean sample and star/galaxy separation}
\label{sec:sg}
Each source carries the SExtractor flags, the value of the DR1 flag map at its centroid (\texttt{FLAGMAP\_CEN}) and the fraction of its isophotal footprint that is flagged. The recommended clean sample (\texttt{CLEAN}\,=\,1) requires $\texttt{FLAGS}\,\&\,{\sim}3 = 0$, i.e.\ it allows the neighbour and blend bits, and \texttt{FLAGMAP\_CEN}\,=\,0 inside the trim. The stars brighter than $K_{\rm s,Vega}\simeq14$ ($K_{\rm s}\simeq15.8$ AB) lie in their own flagged discs (bit 4, Sect.~\ref{sec:issues}) and are therefore not in the clean sample; they are selected with \texttt{FLAGMAP\_CEN}\,=\,0 or 4 (Appendix~\ref{app:bright}).

Stars are identified by \texttt{STAR\_FLAG} $= 1\times$class $+\,2\times$morpho, where class $=$ (\texttt{CLASS\_STAR}\,$>0.9$ and \texttt{MAG\_AUTO}\,$<18.0$), and morpho means that both \texttt{FLUX\_RADIUS} (50\%) and \texttt{FWHM\_IMAGE} are within $3\sigma$ of the stellar locus of the tile and \texttt{MAG\_AUTO}\,$<20.0$. A source is a star if \texttt{STAR\_FLAG}\,$>0$ and a galaxy otherwise. The stellar locus is the running mode of the sizes in 0.25-mag bins, set in $K_{\rm s}=16$--17 and followed to $K_{\rm s}\simeq20$ (Fig.~\ref{fig:selphot}a,b). Fainter than $K_{\rm s}=20$ all sources are classified as galaxies, and the stars outside the $3\sigma$ window between 18 and 20 (about 20--25\%) are counted as galaxies. This lowers the purity of the galaxy sample. From the Besan\c{c}on model of the field (Sect.~\ref{sec:dcounts}), which reproduces our star counts within 16\%, stars make up about 8\% of the galaxy sample at $K_{\rm s}=20$--21, 5\% at 21--22 and 3\% at 22--23, and the stars missed by the selection about 6--7\% at 18.5--19. The ratio of our counts to those of COSMOS2020 rises by about 7\% at $K_{\rm s}=20$ (column $C$ of Table~\ref{tab:counts}), as expected from this contamination. The stellar locus is well defined to $K_{\rm s}\simeq20$ in every tile; the cut classifies 63\,656 stars and 2\,556\,357 galaxies in the per-tile clean samples, and against Gaia and VHS the star selection is 96--98\% complete at $K_{\rm s}=16$--16.5 and 76--79\% at 18.5--19 (Appendix~\ref{sec:locus}).

\subsubsection{Merged field catalogue}
\label{sec:mergesum}
Adjacent tiles overlap, so a source in an overlap is detected in two or more tiles. The 15 tile catalogues are merged into one field catalogue by a mutual-match union within 1\arcsec, which keeps, for each group of detections, the one measured where the inverse-variance weight is the highest (Appendix~\ref{sec:merge}). The merged catalogue has 2\,991\,301 unique sources from the 3\,119\,774 tile detections, 83\,129 stars and 2\,908\,172 galaxies, and 2\,513\,742 sources in the clean sample (60\,619 stars and 2\,453\,123 galaxies). Each source has a unique IAU designation, \texttt{NAME}, built from its windowed position after the astrometric correction; the columns are listed in Appendix~\ref{app:columns}.

\subsubsection{Catalogues and source lists}
\label{sec:products}
The merged field catalogue above is the survey catalogue (ESO category \texttt{SCIENCE.CATALOG}, 2\,991\,301 sources, 105 columns). In addition, every tile has a source list (\texttt{SCIENCE.SRCTBL}) with all its detections, including those of the overlap strips: 200\,384 to 218\,541 rows per list, 3\,119\,774 in total, 107 columns, namely those of the catalogue and two pointers to it (\texttt{ID\_DR1\_GROUP}, \texttt{NAME\_DR1}: identifier and designation of the merged-catalogue source of the detection). Added to the SExtractor measurements are the uncorrected positions, the flag \texttt{ASTCORR} (13 or 14: 386\,285 sources, 414\,634 detections; Appendix~\ref{sec:astrom}) and the scaled aperture errors (Sect.~\ref{sec:noise}). The 128\,473 detections that were not kept in the merged catalogue have \texttt{ID\_DR1}\,=\,$-1$ and the pointers show which kept detection replaced them.

\subsubsection{Effective area}
\label{sec:area}
The areas are computed from the 15 DR1 flag maps projected on one tangent-plane grid of 1.6\arcsec\ cells, so that the overlaps count once. The merged catalogue covers 24.88\,deg$^2$, of which 24.52\,deg$^2$ lie inside the trim of at least one tile. The clean area, where the flag map is 0 in at least one covering tile, is 20.32\,deg$^2$ (19.85\,deg$^2$ if the flag map is required to be 0 in every covering tile). The per-tile sums are 27.04, 26.01 and 21.52\,deg$^2$, which count the overlaps twice. The clean sample then has a density of 123\,700 sources per deg$^2$.

\subsection{Known issues}
\label{sec:issues}
The following limitations are known. The bowls, the cores and spikes of the brightest stars, the region of IC\,2000, the trimmed borders and the pixels of low coverage have their own bits in the flag maps and in \texttt{FLAGMAP\_CEN}; the other items are not flagged and are described here.
\begin{itemize}
\item \textit{Negative sky bowls around bright stars.} The sky subtraction leaves negative halos around stars brighter than $K_{\rm s,Vega}\simeq14$, with a radius (at 0.2\,ADU per 0.2\arcsec\ pixel, about 0.02\,mag in a 2\arcsec\ aperture at the 5$\sigma$ limit) of 160\arcsec\ for $K_{\rm s,Vega}=6$--7 down to 16\arcsec\ at 13.5--14. The discs are flagged with bit 4 (4.44\,deg$^2$ of the 26.01\,deg$^2$ inside the trim); the cores and spikes of the brightest stars with bit 2 (0.69\,deg$^2$). The photometry inside the bowls is biased low. In the two regions also released by \citet{saremi2025}, whose sky subtraction removes a single value per frame, the bowls are not deeper than in that reduction (Appendix~\ref{sec:nasim}).
\item \textit{IC\,2000 in tile 1\_5.} The edge-on galaxy IC\,2000 ($6.6\arcmin\times1.2\arcmin$) is protected by a mask of its own size (Appendix~\ref{sec:sky}); the hand-drawn region is flagged (bit 8, 61\,arcmin$^2$). Two thin vertical streaks are visible in the tile. IC\,2000 is the only object with a hand-drawn mask; the other large galaxy of the field, NGC~1494 (tile \texttt{2\_4}), is protected by the automatic mask of the extended sources and has no flag of its own (Appendix~\ref{sec:nasim}).
\item \textit{Sky around NGC\,1494 in tile 2\_4.} The sky subtraction leaves a dark moat just outside the galaxy and faint streaks beside it, parallel to the pixel columns and several arcminutes long, at a level of a few tens of nJy\,arcsec$^{-2}$ (about 27.5\,mag\,arcsec$^{-2}$, or 1$\sigma$ of the sky in boxes of 10\arcsec). The region is not flagged; the pattern affects only the faint outskirts of the galaxy and the faint sources next to it.
\item \textit{OBs removed in tiles 2\_3, 2\_4 and 2\_5.} Each is the mean of 17 OB stacks instead of 18 (Sect.~\ref{sec:obsel}); the integration time is 3.95 to 4.18\,h per pixel.
\item \textit{Shallow strips and borders.} The noise rises toward the borders; the outer 200 pixels (500 on the left) are trimmed, and a strip about 4\arcmin\ wide at the top and bottom of each tile is 0.1--0.3\,mag shallower. The strips are not flagged; their higher noise is in the weight maps, and \texttt{EDGE\_DIST} gives the distance of a source from the coverage edge. The edge zone is complete to $K_{\rm s}\simeq22$; fainter, its source density is 10\% low at 22--23 and 30--43\% low at 23--24 (Appendix~\ref{sec:density}). Tile \texttt{3\_5} lacks its top strip (1.69\,deg$^2$ inside the trim, against 1.72 to 1.75 for the other tiles).
\item \textit{Astrometric offset of VIRCAM detectors 13 and 14.} In the images the lower-right 13\% of each tile is offset in $\delta$ by $-12$ to $-17$\,mas ($-24$ and $-30$\,mas in \texttt{1\_1}, \texttt{1\_2}, up to $-0.1\arcsec$ locally) with respect to Gaia DR3, while \texttt{CSYER} is tile-wide. The catalogue positions are corrected (residual within $\pm0.8$\,mas) and differ from the image WCS there; the raw positions are kept (Appendix~\ref{sec:astrom}).
\item \textit{Other tile features.} Tile \texttt{3\_1} has the poorest seeing (0.94\arcsec), a bright star with spikes and a bleed column near its top-left corner and a ragged top edge; tile \texttt{2\_1} has a dark vertical streak and a dark column band. A residual banding of channel~4 of detector~4 (about 10\% of the original amplitude) remains in the upper left of every tile. Tile \texttt{3\_4} has a blotchy pattern of dark rings and halos of 400--500 pixel radius around the wings of bright stars in the region $x\approx7000$--11550, $y\approx18000$--22000 pixels (rms of the masked sky map 1.98\,ADU, against a median of 0.89\,ADU over boxes of the tile), inherent to the sky model, and detector 8 of this tile shows alternating offsets of $\pm0.2$--0.7\,ADU between readout channels 3 and 14 (origin not established).
\item \textit{Photometric reliability.} Sources brighter than AB $\simeq15$ are saturated or non-linear, and the weight maps and catalogue errors do not include the correlated noise of the stacks: the noise in 2\arcsec\ apertures is 2.6 times the weight-map prediction and 3.1 times the SExtractor error; the factors and scaled error columns are provided (Sect.~\ref{sec:noise}).
\item \textit{Catalogue.} In the overlapping regions, the photometry of a matched source refers to one tile and the source density is 11.5\% low at $K_{\rm s}=23$--24 (Appendix~\ref{sec:density}); the counts are not corrected for spurious detections or incompleteness; the stellar growth terms \texttt{PSFC\_<tile>} were re-measured on the DR1 catalogues of all 15 tiles, with the procedure that produced the header values, and agree with them within 0.001\,mag (largest difference 0.0008\,mag).
\end{itemize}
A second release is planned, in which the sky subtraction is revisited (bowls, the pattern of tile \texttt{3\_4}, borders) and the astrometry of detectors 13 and 14 is solved jointly across the images.

\subsection{Data access}
\label{sec:access}
The KEDFS DR1 products will be distributed through the ESO Science Archive Facility as a Phase~3 data collection, packaged to the ESO Science Data Products Standard (ESO-044286, version 8): 91 files, 119.3\,GB. For each tile $t$ (\texttt{1\_1} to \texttt{3\_5}) there are the science image \texttt{KEDFS\_DR1\_Ks\_<t>.fits} (\texttt{SCIENCE.IMAGE}, 2.4--2.5\,GB), the maps \texttt{\_weight} (inverse variance, not rescaled), \texttt{\_nexp} (number of exposures per pixel), \texttt{\_flag} and \texttt{\_expmap} (seconds), and the source list \texttt{\_srctbl} (\texttt{SCIENCE.SRCTBL}, 94--102\,MB). The merged catalogue is \texttt{KEDFS\_DR1\_Ks\_catalog.fits} (\texttt{SCIENCE.CATALOG}, 2\,991\,301 sources, 1.28\,GB). Every column has a unit, a UCD and a description in its FITS header. Among the header keywords, \texttt{PHOTZPER}\,=\,0.022\,mag (Sect.~\ref{sec:photq}); \texttt{ABMAGLIM} is the 5$\sigma$ limit in a 2\arcsec\ aperture of Table~\ref{tab:tiles} (Sect.~\ref{sec:depth}); \texttt{CRDER} and \texttt{CSYER} are 0.010\arcsec\ and 0.005\arcsec\ (Appendix~\ref{sec:astrom}); \texttt{PROCSOFT} is \texttt{redpipe 0.1.0}; \texttt{NOISEF2}, \texttt{NOISEF3} and \texttt{ASTCORR} are user keywords. The collection has the DOI \url{https://doi.org/10.18727/archive/117}. Users of DR1 are asked to cite this paper and the DOI. All files were checked for ESO compliance with our own validation script and with \texttt{fitsverify} (clean on the 91 files). Files related to one tile (image, ancillary maps and source list) also passed the format verification of the ESO Phase~3 system.
\section{Galaxy number counts}
\label{sec:counts}
The source counts presented here are derived from the clean galaxy sample of the merged catalogue (Sect.~\ref{sec:cat}). The completeness of our catalogue is estimated by comparing our  counts with those from a deeper external catalogue, COSMOS2020, and not from source-injection simulations (Sect.~\ref{sec:compl}).

\subsection{Differential counts}
\label{sec:dcounts}
\begin{figure}[!t]
\centering
\includegraphics[width=\columnwidth]{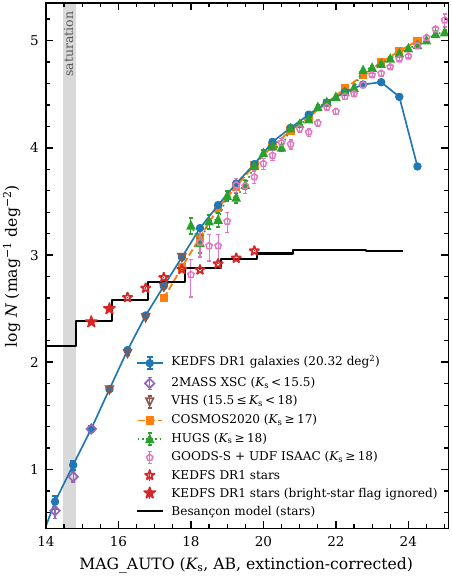}
\caption{Differential number counts of galaxies (clean sample, \texttt{STAR\_FLAG}\,=\,0, extinction-corrected \texttt{MAG\_AUTO}) of the merged catalogue (20.32\,deg$^2$ of unique clean area; blue, Poisson errors) compared with COSMOS2020 CLASSIC (orange, $K_{\rm s}\geq17$), HUGS \citep[green, $K_{\rm s}\geq18$, published bins with their errors;][]{fontana2014} and VLT/ISAAC in GOODS-South and the UDF \citep[pink pentagons, $K_{\rm s}\geq18$, corrected for incompleteness, 0.25-mag bins;][]{retzlaff2010}. The purple diamonds are the galaxies of the 2MASS XSC ($K_{\rm s}<15.5$) and the brown triangles those of VHS ($15.5\leq K_{\rm s}<18$), both counted on the clean area of the survey (20.32\,deg$^2$; Appendix~\ref{app:bright}). The red stars are the counts of the stars (\texttt{STAR\_FLAG}\,$>0$, Poisson errors): open symbols for the clean sample ($16<K_{\rm s}<20$), filled symbols for the sample that ignores the flag of the discs around bright stars ($15<K_{\rm s}<16$; Appendix~\ref{app:bright}). The black line is the Besan\c{c}on model of the Galaxy \citep[version 1612;][and references therein]{robin2003,amores2017} for the 16.89\,deg$^2$ box $l=252.1^\circ$--$260.1^\circ$, $b=-48.7^\circ$ to $-45.6^\circ$, stars out to 100\,kpc, in bins of 1\,mag ($K_{\rm s}$ Vega$+1.827$). The grey band marks the saturation limit of point sources (\texttt{ABMAGSAT}\,=\,14.5--14.8). The galaxy counts are in Table~\ref{tab:counts}; they are not corrected for incompleteness (80\% and 50\% complete relative to COSMOS2020 at $K_{\rm s}=22.61$ and 23.47; Sect.~\ref{sec:compl}).}
\label{fig:counts}
\end{figure}

We compare in Fig.~\ref{fig:counts} the differential counts of galaxies of the clean sample (\texttt{STAR\_FLAG}\,=\,0, \texttt{MAG\_AUTO} corrected for Galactic extinction with the SFD map, 20.32\,deg$^2$ of unique clean area, Sect.~\ref{sec:area}) with COSMOS2020 \citep[CLASSIC catalogue, 1.27\,deg$^2$;][]{weaver2022}, with HUGS \citep{fontana2014}\footnote{Table~3 of \citet{fontana2014} in its electronic form at the CDS (\url{https://cdsarc.cds.unistra.fr/viz-bin/cat/J/A+A/570/A11}); we use the counts computed assuming an extended morphology.} and with the VLT/ISAAC counts from GOODS-South and of the UDF \citep{retzlaff2010}, which are corrected for incompleteness and extend to $K_{\rm s}=25$. Figure~\ref{fig:counts} also shows the counts of the 2MASS Extended Source Catalogue and of VHS at the bright end (Appendix~\ref{app:bright}); the counts are listed in Table~\ref{tab:counts}. The ratio of our counts to those of COSMOS2020 is between 1.00 and 1.10 for $K_{\rm s}=18.5$--22.0 and falls to 0.82 at 22.5--23, 0.65 at 23--23.5 and 0.37 at 23.5--24. The ISAAC counts follow the slope of those of COSMOS2020 and HUGS to $K_{\rm s}=25$ and lie 20--30\% below them at $K_{\rm s}=19.5$--24. Our counts are not corrected for incompleteness: the only completeness that we have is relative to COSMOS2020 (Sect.~\ref{sec:compl}), and a correction with it would turn our counts into those of COSMOS2020 by construction. Fainter than $K_{\rm s}\simeq22$ they are therefore below the true counts (column $C$ of Table~\ref{tab:counts}). Brighter than $K_{\rm s}=22$ the counts changed by less than 0.7\% between an earlier extraction on the stacks and the extraction on the DR1 images. The tile-to-tile scatter of the density at $K_{\rm s}=18$--22 is 2.5 to 9.6\% rms, as expected for field-to-field variance.

\par\noindent\textit{Bright end and stars.} The counts extend to $K_{\rm s}=13.5$, with Poisson errors of 7\% or less fainter than $K_{\rm s}=15$; the bins brighter than the saturation limit of point sources contain only unsaturated, extended sources and are indicative. At the bright end they are compared with the galaxies of the 2MASS Extended Source Catalogue \citep{jarrett2000} and of VHS, and the counts of the stars agree with the Besan\c{c}on model of the Galaxy \citep{robin2003,amores2017} within 16\% over $15<K_{\rm s}<20$ (Fig.~\ref{fig:counts}; Appendix~\ref{app:bright}).

\begin{table}[!t]
\caption{Differential number counts of galaxies (clean sample, \texttt{STAR\_FLAG}\,=\,0, extinction-corrected \texttt{MAG\_AUTO}; Fig.~\ref{fig:counts}) in bins of 0.5\,mag. $K_{\rm s}$: bin centre (AB); $N$: galaxies in the clean sample of the merged catalogue; $A$: unique clean area (deg$^2$, Sect.~\ref{sec:area}); $\log N$: logarithm of $N/A/0.5$ (mag$^{-1}$ deg$^{-2}$) with the Poisson error in dex ($0.434/\sqrt{N}$); $C$: count-ratio completeness relative to COSMOS2020 (Sect.~\ref{sec:compl}), for $K_{\rm s}\geq18$; as a ratio of counts it can exceed 1. The bins at $K_{\rm s}<14.8$ are at or brighter than the saturation limit (\texttt{ABMAGSAT}\,=\,14.5--14.8) and contain only unsaturated extended sources.}
\label{tab:counts}
\centering\footnotesize\setlength{\tabcolsep}{4pt}
\begin{tabular}{rrrcc}
\toprule
$K_{\rm s}$ & $N$ & $A$ & $\log N$ & $C$ \\
\midrule
13.75 & 18 & 20.32 & $0.248\pm0.102$ & -- \\
14.25 & 51 & 20.32 & $0.701\pm0.061$ & -- \\
14.75 & 112 & 20.32 & $1.042\pm0.041$ & -- \\
15.25 & 244 & 20.32 & $1.380\pm0.028$ & -- \\
15.75 & 570 & 20.32 & $1.749\pm0.018$ & -- \\
16.25 & 1\,319 & 20.32 & $2.113\pm0.012$ & -- \\
16.75 & 2\,780 & 20.32 & $2.437\pm0.008$ & -- \\
17.25 & 5\,212 & 20.32 & $2.710\pm0.006$ & -- \\
17.75 & 9\,694 & 20.32 & $2.979\pm0.004$ & -- \\
18.25 & 18\,111 & 20.32 & $3.251\pm0.003$ & 1.15 \\
18.75 & 29\,725 & 20.32 & $3.466\pm0.003$ & 1.00 \\
19.25 & 47\,255 & 20.32 & $3.667\pm0.002$ & 1.00 \\
19.75 & 71\,574 & 20.32 & $3.848\pm0.002$ & 0.96 \\
20.25 & 115\,373 & 20.32 & $4.055\pm0.001$ & 1.03 \\
20.75 & 155\,885 & 20.32 & $4.186\pm0.001$ & 1.00 \\
21.25 & 207\,191 & 20.32 & $4.309\pm0.001$ & 0.99 \\
21.75 & 268\,443 & 20.32 & $4.422\pm0.001$ & 0.94 \\
22.25 & 336\,266 & 20.32 & $4.520\pm0.001$ & 0.87 \\
22.75 & 395\,354 & 20.32 & $4.590\pm0.001$ & 0.77 \\
23.25 & 415\,745 & 20.32 & $4.612\pm0.001$ & 0.61 \\
23.75 & 303\,390 & 20.32 & $4.475\pm0.001$ & 0.35 \\
24.25 & 68\,097 & 20.32 & $3.826\pm0.002$ & 0.06 \\
\bottomrule
\end{tabular}
\end{table}

\subsection{Completeness relative to COSMOS2020}
\label{sec:compl}
\begin{figure}[!t]
\centering
\includegraphics[width=\columnwidth]{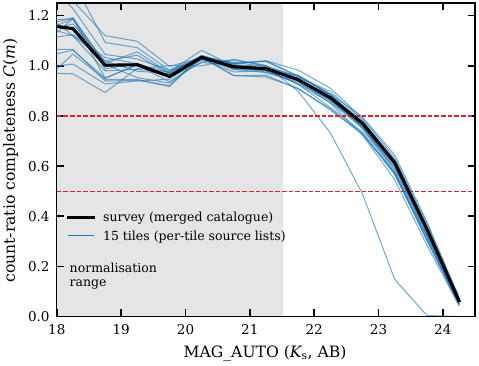}
\caption{Completeness of the counts, the ratio to COSMOS2020 divided by its pooled value in the normalisation range $K_{\rm s}=18$--21.5 (shaded), for the survey (black; merged catalogue over the unique clean area) and the 15 tiles (blue; source list of each tile over its own clean area); the dashed lines mark 80\% and 50\%.}
\label{fig:compl}
\end{figure}

Without source-injection simulations, we estimate the completeness of our counts empirically, with the counts of COSMOS2020, which is complete to fainter magnitudes, as the reference. In each magnitude bin, we take the ratio of our counts to those of COSMOS2020 and divide it by the pooled ratio over $K_{\rm s}=18.0$--21.5, i.e.\ the ratio of the counts summed over these seven bins, where both catalogues are complete (normalisation of 1.064 for the survey, from the merged catalogue; ranging from 1.007 to 1.140 from the source list of each tile over its own clean area). The normalisation removes the difference in mean density between the two fields, and the normalised ratio is the completeness $C$.
As a ratio of counts, $C$ can exceed 1: brighter than $K_{\rm s}\simeq18.5$ the COSMOS2020 counts fall below ours (our counts are 27 times higher at 16--16.5, where its 1.27\,deg$^2$ contain three galaxies), and at 18--18.5 ($C=1.15$; about 930 COSMOS2020 galaxies) the Poisson error and the cosmic variance of the reference and the stellar contamination of our sample (Sect.~\ref{sec:sg}) are together of this order. The 21.0--21.5 bin has a ratio of 0.983 of the pooled level. The counts fall to 80\% and 50\% of the normalised counts at $K_{\rm s}=22.61$ and 23.47 for the whole survey, and at 22.38--22.73 and 23.34--23.52 among tiles (Fig.~\ref{fig:compl}). These are relative limits: they assume that COSMOS2020 is complete to $K_{\rm s}\simeq24$, contain the cosmic variance of the 1.27\,deg$^2$ of the reference, and are upper limits because the counts include spurious detections at the 1.5$\sigma$ threshold; no source-injection test has been made. The survey-wide values include the shallower borders of all tiles, which make up 17\% of the clean area. The source density of the merged catalogue is smooth across the tile overlaps (Fig.~\ref{fig:densmap}); the overlaps and the edge zone of the tiles lose sources only fainter than $K_{\rm s}=23$ and 22, respectively (Appendix~\ref{sec:density}).

\section{Summary}
\label{sec:summary}
We have presented the first data release (DR1) of KEDFS, the \Ks-band survey of the Euclid Deep Field South carried out with VISTA/VIRCAM (ESO Large programme 106.21LU.001). DR1 combines 11\,720 frames (195\,h in total, 4.0--4.9\,h per pixel) in 15 contiguous tiles that cover a unique sky area of 24.5\,deg$^2$ within the trimmed region (20.3\,deg$^2$ free of flagged regions). The data were reduced with a Python pipeline and calibrated to the AB system on VHS DR5 point sources. The median 5$\sigma$ depth in 2\arcsec\ apertures is 23.26\,AB with a median point-source FWHM of 0.89\arcsec; the noise in a 2\arcsec\ aperture is 2.6 times that predicted by the weight maps.
The zero points are tied to VHS to better than 0.002\,mag per tile. Source photometry in overlapping tiles is consistent within 0.0095\,mag rms (total zero-point uncertainty 0.022\,mag). The image astrometry is tied to Gaia DR3 with an rms scatter of 5.0\,mas.
The merged catalogue has 2.99 million sources, 2.51 million of them in the clean sample. The galaxy counts are 80\% and 50\% complete relative to COSMOS2020 at $K_{\rm s}=22.61$ and 23.47, respectively. The known limitations are the negative sky bowls around bright stars, the shallower tile borders, and an astrometric offset of 12--17\,mas (24--30\,mas in two tiles) of two of the 16 detectors in the images (Sect.~\ref{sec:issues}); the catalogue is not complete to the image depth, and the counts are not corrected for spurious detections.

Surveys such as HUGS reach much greater depths over small areas. Although KEDFS is not the deepest \Ks\ survey, it combines a 5$\sigma$ depth of \Ks$\simeq  23.3$ (in 2\arcsec\ apertures)  over a contiguous field of 24.5\,deg$^2$. The public KEDFS DR1 allows a homogeneous near-infrared selection of different classes of sources over an area large enough to contain field galaxies, groups, clusters and large-scale structure at low to intermediate redshift, in a patch of sky that will be observed intensively in the coming years, by the \textit{Euclid} Deep Field South survey and by the Rubin Observatory LSST as one of its Deep Drilling Fields \citep{ivezic2019}.

The \Ks\ band extends the Euclid-NISP coverage beyond 2\,$\mu$m. At $z\simeq3$--4 it brackets, with $H$, the Balmer and 4000\,\AA\ breaks, which constrains photometric redshifts; at $1\lesssim z\lesssim3$, it samples the rest-frame optical continuum, on which the stellar-mass estimates mostly rely. At the 80\% completeness limit of the counts ($K_{\rm s}=22.6$), 90\% of the galaxies more massive than about $10^{9.7}$, $10^{10.0}$, $10^{10.2}$, $10^{10.6}$ and $10^{10.9}\,M_\odot$ at $z\simeq0.9$, 1.1, 1.4, 1.75 and 2.25 are brighter than this limit (\citealt{chabrier2003} IMF; estimated from COSMOS2020, \citealt{weaver2022}). Over the survey area of 24.5\,deg$^2$, this gives about $10^5$ galaxies more massive than $10^{10}\,M_\odot$ at $1<z<1.25$. Such samples reach the massive end of the galaxy population and the rare environments of the most massive structures, among them the clusters selected through their Sunyaev--Zel'dovich effect, such as SPT-CLJ0421$-$4845 at $z=1.38$ \citep{strazzullo2019}, where the galaxies can be compared with those of the field at the same redshift and with the same data.

The images, weight and flag maps, source lists and the merged catalogue will be distributed through the ESO Phase~3 archive (Sect.~\ref{sec:access}), with the DOI \url{https://doi.org/10.18727/archive/117}.

\begin{acknowledgements}
Based on observations collected at the European Southern Observatory under ESO programme 106.21LU.001.
This work has received support from the Next Generation European Union PRIN 2022 20225E4SY5 -- ``From ProtoClusters to Clusters in one Gyr'', the INAF Astrofisica Fondamentale GO Grant 2022 ``Environmental quenching efficiency across the virial volume of the most massive, most distant clusters'' and the INAF Astrofisica Fondamentale Large Grant 2023 ``Witnessing the Birth of the Most Massive Structures of the Universe''.

We acknowledge the computing centre of INAF -- Osservatorio Astronomico di Trieste, under the coordination of the CHIPP project \citep{bertocco2020,taffoni2020}, for the availability of computing resources and support. This work made use of PLEIADI, a computing infrastructure installed and managed by INAF-USCVIII. We thank G.~Maggio, system administrator of the computing clusters of the Osservatorio Astronomico di Trieste, for continuous support.

This work has made use of data from the European Space Agency (ESA) mission \textit{Gaia} (\url{https://www.cosmos.esa.int/gaia}), processed by the \textit{Gaia} Data Processing and Analysis Consortium (DPAC, \url{https://www.cosmos.esa.int/web/gaia/dpac/consortium}). Funding for the DPAC has been provided by national institutions, in particular the institutions participating in the \textit{Gaia} Multilateral Agreement.

This publication makes use of data products from the Two Micron All Sky Survey, which is a joint project of the University of Massachusetts and the Infrared Processing and Analysis Center/California Institute of Technology, funded by the National Aeronautics and Space Administration and the National Science Foundation.

Based on observations obtained as part of the VISTA Hemisphere Survey, ESO Programme ID 179.A-2010 (PI: McMahon) \citep{mcmahon2013}; the VISTA data were processed by the VISTA Data Flow System \citep{irwin2004} and are curated by the VISTA Science Archive \citep{cross2012}, which is built on the WFCAM Science Archive \citep{hambly2008}. The VHS images and catalogues were obtained from the ESO Science Archive Facility with DOI \url{https://doi.org/10.18727/archive/57}.

The NASIM images of \citet{saremi2025} were retrieved from Zenodo (\url{https://doi.org/10.5281/zenodo.16152699}). The HUGS counts were obtained from the VizieR catalogue access tool, CDS, Strasbourg, France (DOI: 10.26093/cds/vizier). The star-count predictions were computed with the 
  web service of the Besan\c{c}on model of the Galaxy (\url{https://model.obs-besancon.fr}) \citep{robin2003,amores2017}. This research has made use of the NASA/IPAC Infrared Science Archive, which is funded by the National Aeronautics and Space Administration and operated by the California Institute of Technology, and of Astropy \citep{astropy2013,astropy2018,astropy2022}, NumPy \citep{harris2020}, SciPy \citep{virtanen2020} and Matplotlib \citep{hunter2007}.
\end{acknowledgements}

\bibliographystyle{aa}
\bibliography{references}

\begin{appendix}
\section{Details of the data reduction}
\label{app:red}
This appendix defines the exposure time of the tiles (Sect.~\ref{sec:obstab}), describes the pre-reduction, the background subtraction and the astrometric solution, summarised in Sect.~\ref{sec:redsum}, and lists the properties of the stacks (Table~\ref{tab:tiles2}).

\subsection{Definition of the exposure time}
\label{app:texp}
Throughout the paper, and in Fig.~\ref{fig:foot} and Table~\ref{tab:tiles}, the exposure time $t_{\rm exp}$ of a tile is the median over its pixels of the exposure-time map of the released image (header keyword \texttt{EXPTIME}). This map is the number of combined 60\,s frames that cover each pixel with a valid detector pixel, times 60\,s (Sect.~\ref{sec:dr1}); it is made from the frames that were actually combined (\texttt{NCOMBINE}), so that it refers to what went into the final image after the selection of OBs and frames (Sect.~\ref{sec:obsel}), and not to the data collected. The collected frames are given separately (column ``Coll.'' of Table~\ref{tab:tiles}): 12\,356 science frames (without aborted templates), of which 11\,720 are combined. A pixel does not receive all the frames of its tile: the 16 detectors of VIRCAM are separated by wide gaps, so that one pointing (pawprint) covers only part of the tile, which is filled by six pawprints offset from one another. A typical pixel is therefore covered by about one third of the frames, about 14 of the 42 frames of an OB, and $t_{\rm exp}$ is 0.33 times the number of combined frames times 60\,s (e.g.\ 4.17\,h from the 754 frames, i.e.\ 12.6\,h of frames, of tile \texttt{1\_1}).

\subsection{Pre-reduction}
\label{sec:prered}
The raw frames are corrected for detector non-linearity with the per-detector polynomial of the 2021 coefficient set, dark-subtracted and flat-fielded with master dark and twilight-flat frames built from the calibration stream of the nights concerned.

\par\noindent\textit{Frame and OB selection.} Frames and OBs are rejected when a readout glitch (column offsets at the 1--2\% level) or an anomalous noise ratio of a detector is found. This removed single frames in several tiles and a complete OB in tiles \texttt{2\_3}, \texttt{2\_4} and \texttt{2\_5} (Sect.~\ref{sec:obs}); in \texttt{2\_3} the OB is excluded before the first sky pass.

\subsection{Background subtraction}
\label{sec:sky}
The sky is subtracted from each frame, detector by detector, in two passes. In the first pass, the sky of a frame is the mean of the ten frames nearest in time (five before and five after, in sequences without gaps longer than 0.04\,d), each divided by its median; the mean is scaled to the median of the frame and subtracted. No object mask is used, and this pass serves only the source detection, the astrometric solution and a first stack of the tile. After it, the weight and flag maps of the individual frames are built with WeightWatcher~1.12 \citep{marmo2008} from the normalised flat field, the dark frame and a map of the cosmic-ray hits of each frame.

\par\noindent\textit{Second-pass sky and masks.} The second pass starts again from the pre-reduced frames. The sky of a frame is the mean of the 26 neighbouring frames (13 on each side, in sequences without gaps longer than 0.02\,d), normalised in the same way, from which the pixels of the source mask are excluded. The source mask is the SExtractor segmentation of a first stack of the tile, with every run of masked pixels lengthened by 20\%, together with a rule-based mask of bright stars and large galaxies (circles around the 2MASS stars, with a radius that grows with their brightness, and ellipses of nine times the measured semi-axes around the extended sources; a hand-drawn ellipse of the size of IC\,2000 in tile \texttt{1\_5}). After the subtraction of the sky two further steps are applied to each frame and detector: the median of the unmasked pixels of every detector row is subtracted, which removes the stripes along the rows, and the smoothest plane of a B$_3$-spline \emph{\`a trous} wavelet transform with eight planes, computed outside an enlarged version of the mask, is subtracted as a residual background on scales larger than about 128 pixels (43\arcsec). No background is subtracted in the stacking. This pass is run twice: the masks of the second iteration are built from the OB-mean stack of the first.

\par\noindent\textit{Column correction of detector 4.} A pattern in the columns of readout channel~4 of detector~4 is corrected during the second pass in 12 tiles. In the first three tiles (\texttt{1\_1}, \texttt{1\_2}, \texttt{1\_3}), which had been accepted before this correction was developed, it was applied afterwards, and the detector-4 stacks, the OB stacks and the tile were rebuilt. The difference with respect to the earlier product is about $-0.1\sigma$ of the sky noise in three strips of this channel, and the zero point changes by less than $10^{-4}$\,mag. The correction removes about 90\% of the pattern (residual below $0.02\sigma$ of the pixel noise). A scan of all detector channels of five tiles finds no other defect of this kind; in one of them, \texttt{3\_4}, it shows alternating offsets between the readout channels of detector~8 (Sect.~\ref{sec:issues}).

\subsection{Astrometric solution}
\label{sec:astrom}
SExtractor~2.28.0 \citep{bertin1996} catalogues of the individual frames are fed to SCAMP~2.15.0 \citep{bertin2006}, which finds an astrometric solution for each frame against Gaia DR3 \citep{gaiadr3}, with the positions propagated to the epoch 2021.9 of the observations.

\par
\begin{figure*}[!t]
\centering
\includegraphics[width=\textwidth]{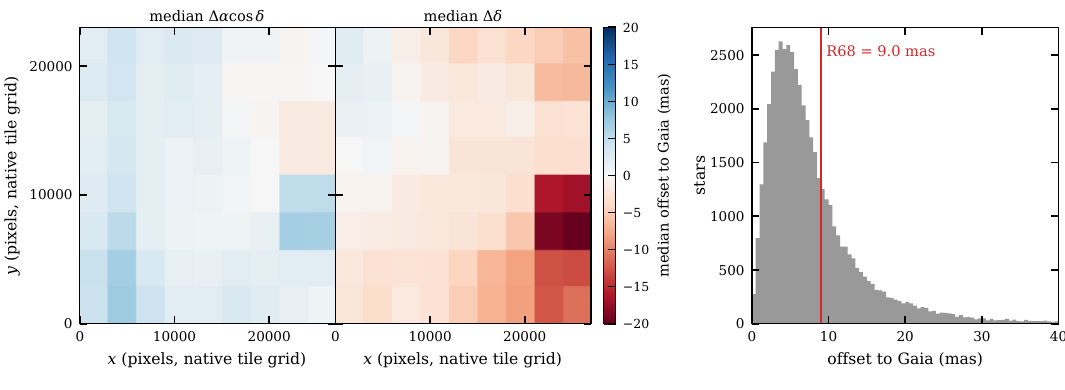}
\caption{Astrometry against Gaia DR3. Left and middle: median offset in right ascension and in declination (ours$-$Gaia) of the stars of the 15 tiles stacked in the native tile grid, in cells of $3000\times2875$ pixels with at least 30 stars; the two maps share the axes and the colour scale (mas); the lower-right excursion in declination is visible. Right: distribution of the radial offset about the pooled median offset; the line marks the 68\% radius.}
\label{fig:astrom}
\end{figure*}

\noindent\textit{Accuracy against Gaia DR3.} We match 50\,745 stars (\texttt{STAR\_FLAG}\,$>0$, clean, $S/N>20$) to Gaia DR3 (epoch 2021.9, matching radius 1\arcsec). The pooled offset is $(+1.82, -2.62)$\,mas in $(\alpha\cos\delta,\delta)$, the scatter is 4.5 and 5.4\,mas per axis (NMAD; geometric mean 5.0\,mas), and 68\% (95\%) of the stars are within 9.0 (26)\,mas of the median (Fig.~\ref{fig:astrom}). Per tile, the offsets are $+0.7$ to $+3.5$\,mas in RA and $-3.7$ to $-1.9$\,mas in Dec and the 68\% radius is 8.2 to 10.2\,mas. The scatter grows from 3.9 and 4.6\,mas per axis at $K_{\rm s}=16$--17 to 6.2 and 7.2\,mas at 19--20. Between tiles, the offsets of the stars in the 14 overlaps are between $-2.7$ and $+3.8$\,mas in RA and between $-10.3$ and $-0.3$\,mas in Dec.

The residuals are not uniform. In the lower-right region of the native tile grid ($x>20000$, $y<11500$ pixels, 13\% of each tile; Fig.~\ref{fig:astrom}) the median $\delta$ offset is $-16.6$ to $-12.2$\,mas in 13 tiles and $-23.9$ and $-29.7$\,mas in tiles \texttt{1\_1} and \texttt{1\_2}, against $-3.6$ to $-1.2$\,mas outside this region. The tile grid is aligned with the detector array, divided into an array of $4\times4$ cells, each covered by one detector in every observing block.
In the 13 normal tiles the median $\delta$ offset is $-11.6$ and $-17.6$\,mas for detectors 13 and 14 (tile-to-tile scatter 2.0 and 1.5\,mas), against $-6.2$ to $+1.9$\,mas for the other 14 detectors.
In tiles \texttt{1\_1} and \texttt{1\_2} it is $-50$ and $-52$\,mas for detector 13, with a gradient along the detector (from $-118$ to $-9$\,mas), and $-30$ and $-34$\,mas for detector 14, because the distortion polynomial of detector 13 converged to a different SCAMP solution. We adopt for DR1 a systematic offset below 4\,mas per tile and a 68\% radius of 0.010\arcsec\ for stars with $S/N>20$ (keywords \texttt{CRDER}, \texttt{CSYER}), with local residuals relative to the rest of the tile of up to 0.015\arcsec\ in the lower-right region and 0.03\arcsec\ (up to 0.1\arcsec\ along detector 13) in tiles \texttt{1\_1} and \texttt{1\_2}.

\par\noindent\textit{Correction of the catalogue positions.} The offset is corrected in the positions of the catalogue and source lists (\texttt{RAJ2000}, \texttt{DEJ2000}, \texttt{RA\_ISO}, \texttt{DEC\_ISO}, the name), not in the images. For each tile and axis the offset of the stars is modelled as a constant plus $a_{13}F_{13}+a_{14}F_{14}$, with $F_{13}$, $F_{14}$ the fractions of the exposure at the position that come from detectors 13 and 14 (from the SCAMP solutions of all frames); $F_{13}a_{13}+F_{14}a_{14}$ is subtracted from sources with $F_{13}+F_{14}\geq0.01$. In the normal tiles $a_{13}=-6.7$ to $-12.0$\,mas and $a_{14}=-14.6$ to $-19.4$\,mas in $\delta$ (at most 6.3\,mas in $\alpha$); in \texttt{1\_1} and \texttt{1\_2} $a_{13}$ is a polynomial in $y$, and the shifts reach 0.1\arcsec. The positions before the correction are kept (\texttt{RAJ2000\_RAW}, \texttt{DEJ2000\_RAW}), \texttt{ASTCORR} flags the shifted sources, and the image headers carry \texttt{ASTCORR}\,=\,\texttt{F}; the separations \texttt{GAIA\_SEP}, \texttt{VHS\_SEP}, \texttt{TM\_SEP} refer to the uncorrected positions. Afterwards the median $\delta$ offset of the lower-right region relative to the rest of the tile is within $\pm0.8$\,mas in all tiles (before: $-10$ to $-15$\,mas, and $-27$ and $-31$\,mas in \texttt{1\_1}, \texttt{1\_2}), and the 68\% (95\%) radius of the position differences about the median of each tile goes from 8.9 (25.6) to 8.1 (22.7)\,mas, and the scatter (geometric mean of the NMAD of the two axes) from 5.0 to 4.7\,mas. In a 2-fold cross-validation (fit on even, test on odd \texttt{NUMBER}) the held-out stars of the region have $-0.2$\,mas after the correction (median of the normal tiles; $-10.9$ before) and $+1.5$\,mas in \texttt{1\_1}, \texttt{1\_2}, where the star-to-star scatter in the two detectors stays large (68\% radius 39 and 26\,mas). The catalogue positions in the lower-right region therefore differ from the image WCS, by up to 0.1\arcsec\ in \texttt{1\_1}, \texttt{1\_2}.

\begin{table*}
\caption{Properties of the DR1 stacks by tile. Prod.: internal version of the accepted stack (v011: standard chain; v011dc: column correction of detector 4 applied to the earlier product, Appendix~\ref{sec:sky}; v012: re-reduction of \texttt{1\_5} with a galaxy-sized IC\,2000 mask and of \texttt{2\_3} without OB 2876543). MAGZERO: AB zero point of the stack before the rescaling to 10\,nJy; $A_{\rm trim}$: area inside the release trim; $A_{\rm clean}$: area with flag map $=0$; $N_{\rm clean}$: clean sources of the per-tile catalogue. Areas in deg$^2$; the per-tile values count the overlaps twice, the last row gives the overlap-free values of the merged catalogue.}
\label{tab:tiles2}
\centering\footnotesize\setlength{\tabcolsep}{3pt}
\begin{tabular}{llcrrr}
\toprule
Tile & Prod. & MAGZERO & $A_{\rm trim}$ & $A_{\rm clean}$ & $N_{\rm clean}$ \\
\midrule
1\_1 & v011dc & 30.4447 & 1.75 & 1.44 & 167\,842 \\
1\_2 & v011dc & 30.4544 & 1.73 & 1.44 & 174\,850 \\
1\_3 & v011dc & 30.4607 & 1.73 & 1.46 & 180\,740 \\
1\_4 & v011 & 30.4550 & 1.74 & 1.42 & 176\,592 \\
1\_5 & v012 & 30.4312 & 1.75 & 1.47 & 171\,165 \\
2\_1 & v011 & 30.4403 & 1.74 & 1.45 & 174\,905 \\
2\_2 & v011 & 30.4481 & 1.73 & 1.41 & 174\,623 \\
2\_3 & v012 & 30.4442 & 1.74 & 1.45 & 181\,485 \\
2\_4 & v011 & 30.4353 & 1.73 & 1.40 & 170\,440 \\
2\_5 & v011 & 30.4454 & 1.73 & 1.44 & 175\,179 \\
3\_1 & v011 & 30.4461 & 1.72 & 1.43 & 170\,411 \\
3\_2 & v011 & 30.4428 & 1.74 & 1.42 & 182\,200 \\
3\_3 & v011 & 30.4434 & 1.75 & 1.45 & 173\,730 \\
3\_4 & v011 & 30.4401 & 1.75 & 1.44 & 177\,000 \\
3\_5 & v011 & 30.4372 & 1.69 & 1.41 & 168\,851 \\
\midrule
Sum / median & & 30.431--30.461 & 26.01 & 21.52 & 2\,620\,013 \\
Merged (unique) & & & 24.52 & 20.32 & 2\,513\,742 \\
\bottomrule
\end{tabular}
\end{table*}

\section{Further tests of the photometry and of the star selection}
\label{app:phot}

\begin{figure*}[!t]
\centering
\includegraphics[width=\textwidth]{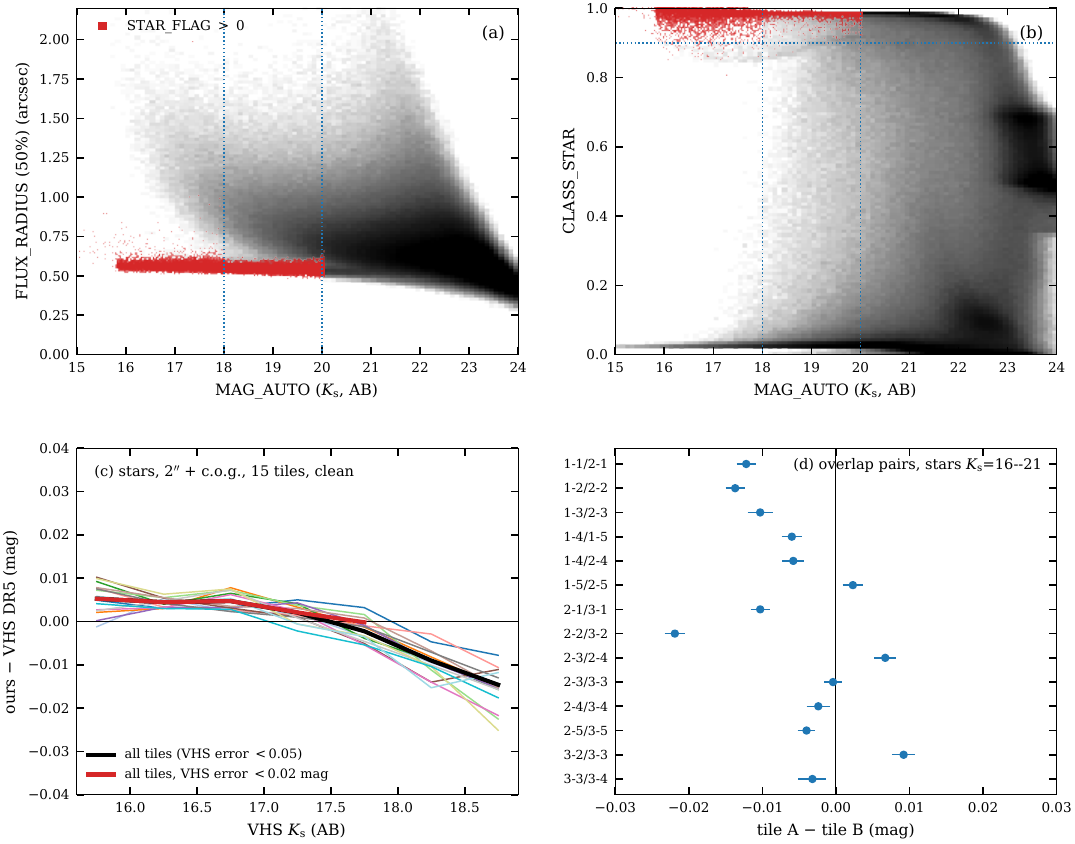}
\caption{Star/galaxy selection (top) and photometric accuracy (bottom). (a) Half-light radius (\texttt{FLUX\_RADIUS} at 50\%) against \texttt{MAG\_AUTO} for the clean sources of the merged catalogue (grey density, logarithmic scale). (b) \texttt{CLASS\_STAR} against \texttt{MAG\_AUTO} for the same sources; the horizontal dotted line is the class limit of 0.9. In (a) and (b) the red points are the sources with \texttt{STAR\_FLAG}\,$>0$ and the vertical dotted lines mark the limits at $K_{\rm s}=18$ (class) and 20 (morphology). (c) Median of ours$-$VHS DR5 (2\arcsec\ aperture corrected to 6\arcsec) for clean stars against the VHS magnitude, one line per tile; the thick lines are the median of the stars of the 15 tiles (black) and of those with a VHS error below 0.02\,mag (red), in bins of the VHS magnitude: the decline at VHS AB\,$>17.5$ vanishes for the high-S/N stars and is attributed to the VHS photometry (Sect.~\ref{sec:photq}). (d) Median difference of the stars in the overlap of the 14 tile pairs (A minus B; standard errors).}
\label{fig:selphot}
\end{figure*}

\subsection{Photometry against VHS and 2MASS}
\label{app:photvhs}
The tests described below complete those of Sect.~\ref{sec:photq}, with the same stars and photometry.

\par\noindent\textit{Trend with magnitude.} The median offset over the calibration range (VHS AB\,$=15.5$--19.0) is $-0.0004$\,mag for the stars of the 15 tiles ($-0.0018$ to $+0.0014$ per tile, rms 0.0011), but the residual is not flat (Fig.~\ref{fig:selphot}c): ours$-$VHS is $+0.004$ to $+0.005$ at VHS AB\,$=15.5$--17, $+0.002$ at 17--17.5 and falls to $-0.002$, $-0.009$ and $-0.015$\,mag at 17.5--18, 18--18.5 and 18.5--19. The decline is a property of the VHS reference at its faint end: the median VHS error rises from 0.010 to 0.024, 0.036 and 0.046\,mag in the same bins, and for the stars with a VHS error below 0.02\,mag the residual is constant, $+0.0044$, $+0.0047$, $+0.0021$ and $0.0000$\,mag at 16--16.5, 16.5--17, 17--17.5 and 17.5--18; with a VHS error below 0.03\,mag the 18--18.5 bin is $-0.0075$\,mag in VHS magnitude and $+0.0016$ in our magnitude. It does not depend on the aperture (a 3\arcsec\ aperture with its own curve of growth gives the same trend within 0.002\,mag; \texttt{MAG\_AUTO} has a different, opposite trend, from $-0.005$ at 15.5--16 to $+0.014$ at 18--18.5). For high-S/N VHS stars the offset is therefore $+0.004$\,mag (our magnitudes fainter) instead of zero, well inside the zero-point uncertainty given below.

\par\noindent\textit{Bright end.} Brighter than VHS AB\,$\simeq15$ the offset grows, to $+0.019$ at 14.5--15 and $+0.051$ and $+0.078$\,mag at 14--14.5 and 13.5--14, where the saturation of our images sets in (\texttt{ABMAGSAT}\,=\,14.5--14.8); the bin at 15.5--16 ($+0.005$) is on the plateau at 16--17. Our magnitudes are fainter than those of VHS for sources brighter than AB $\simeq14.8$ ($K_{\rm s,Vega}\simeq13$) because of saturation and non-linearity, and the photometry of sources brighter than AB $\simeq15$ is not reliable.

\par\noindent\textit{Colour term, 2MASS and curve of growth.} The residual colour term against $G-K_{\rm s}$ of Gaia is between $-0.0025$ and $+0.0013$ mag per mag. Against 2MASS stars of $K_{\rm s,2MASS}=14.0$--14.8 we find ours$-$2MASS of $+0.007$ to $+0.038$\,mag (median $+0.022$); the largest offsets (\texttt{1\_5}, \texttt{3\_2}) are those of VHS with respect to 2MASS in those fields ($+0.031$, $+0.028$\,mag). The stellar curve of growth is $m(2\arcsec)-m(6\arcsec)=0.246$\,mag, and \texttt{MAG\_AUTO} is fainter than the 6\arcsec\ aperture magnitude by 0.008 to 0.012\,mag.

\subsection{Stellar locus and stars}
\label{sec:locus}
The half-light radius and the \texttt{CLASS\_STAR} index of the clean sources of the merged catalogue are shown against magnitude in Fig.~\ref{fig:selphot}a,b. The stellar locus is well defined to $K_{\rm s}\simeq20$ in every tile; fainter than that it is lost in the galaxy population. The loci are 0.524 to 0.568\arcsec\ in \texttt{FLUX\_RADIUS} (50\%) and 0.852 to 0.925\arcsec\ in FWHM (not shown), with $\sigma$ of 0.05--0.08 and 0.08--0.15 pixels. The stars brighter than $K_{\rm s}=18$ have $\texttt{CLASS\_STAR}>0.9$, and fainter than that the morphological cut follows the locus in size, which at $K_{\rm s}=18$--20 still has $\texttt{CLASS\_STAR}$ close to 1 (Fig.~\ref{fig:selphot}b). The star/galaxy cut of Sect.~\ref{sec:sg} classifies 63\,656 stars and 2\,556\,357 galaxies in the per-tile clean samples (2958 stars per deg$^2$, 2688 to 3379 among tiles). Against Gaia and VHS stellar sources (not used in the selection) the completeness of the star selection is 0.958 (Gaia) and 0.981 (VHS) at $K_{\rm s}=16$--16.5 and 0.762 and 0.787 at 18.5--19; its purity in the two magnitude bins is 0.982 and 0.894.

\section{Comparison with the NASIM reduction}
\label{sec:nasim}
\citet{saremi2025} reduced the same VIRCAM frames with NASIM, a pipeline optimised for low surface brightness (one sky value per frame and a polynomial residual sky on the stack), and released the images of two regions, around IC~2000 and NGC~1494 (0.081 and 0.063\,deg$^2$)\footnote{\url{https://doi.org/10.5281/zenodo.16152699}}. We compared them with DR1 over the same 0.14\,deg$^2$ (0.12\,deg$^2$ outside our flagged areas), measuring both images with the same code; the NASIM images are released without weight maps. Images of two further regions are among the input files of the figures of that paper; they are not considered here, because their status as products is not documented.

\par\noindent\textit{Flux scale.} Measured on the same stars, the NASIM zero point is brighter than ours in 6\arcsec\ apertures by 0.082\,mag in the region of IC~2000 and by 0.019\,mag in that of NGC~1494 (the difference is below 0.01\,mag at 2\arcsec), and the offset varies inside the regions: in $3\times3$ cells of the regions of IC~2000 and NGC~1494 the median of DR1$-$VHS is uniform (rms of the cells 0.012 and 0.007\,mag), while that of NASIM$-$VHS goes from $-0.05$ to $-0.12$\,mag and from $-0.09$ to $+0.06$\,mag.

\par\noindent\textit{Image quality and astrometry.} The Moffat FWHMs of the stacked stars agree within 0.03\arcsec\ (0.82 and 0.83\arcsec\ in DR1, 0.85 and 0.81\arcsec\ in NASIM). Against \textit{Gaia} DR3 the DR1 positions have $R_{68}=8$ and 7\,mas in the two regions, the NASIM ones 71 and 86\,mas.

\par\noindent\textit{Depth and background.} The empty-aperture 5$\sigma$ depth in 2\arcsec\ apertures of DR1 is 0.07\,mag deeper in the region of NGC~1494, where the two exposures are equal, and 0.35\,mag deeper in that of IC~2000, for which the NASIM exposure is not given. The completeness relative to COSMOS2020 (Sect.~\ref{sec:counts}) reaches 80\% and 50\% at $K_{\rm s}=22.87$ and 23.57 in DR1 and at 22.60 and 23.21 in NASIM in the region of NGC~1494, and at 22.04 and 23.34 against 21.63 and 22.38 in that of IC~2000. On scales of 30--120\arcsec\ the rms of the background is 1.5--2.4 times lower in DR1; the 3$\sigma$ limit measured in $10\arcsec\times10\arcsec$ boxes is 26.4\,mag\,arcsec$^{-2}$ in DR1 and 25.8--25.9 in NASIM (the 27.7\,mag\,arcsec$^{-2}$ quoted by \citealt{saremi2025} is reproduced, 27.9, if the pixel noise is scaled as white noise). Around the 38 stars with $K_{\rm s,Vega}<13$ of the two regions the sky of DR1 is at $-7\pm4$\,nJy\,arcsec$^{-2}$ at 38--65\arcsec, inside the flagged discs, and at $+3\pm2$ at 65--150\arcsec; that of NASIM is at $-11\pm9$ and $-10\pm4$\,nJy\,arcsec$^{-2}$.

\par
\begin{figure*}[!t]
\centering
\includegraphics[width=\textwidth]{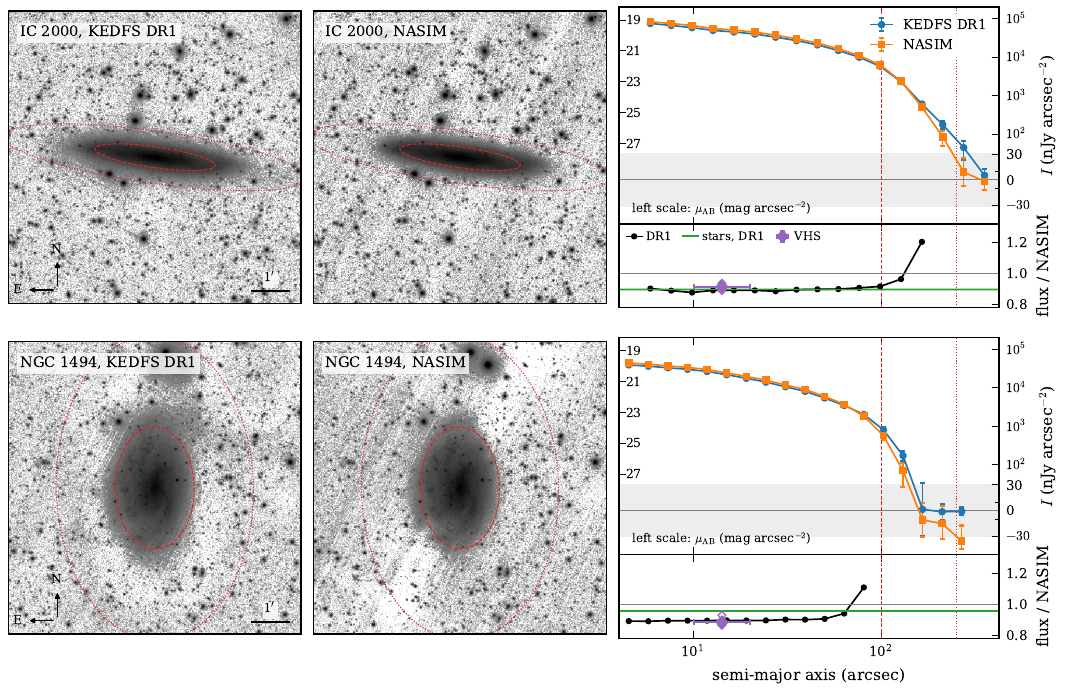}
\caption{IC~2000 (top) and NGC~1494 (bottom) in KEDFS DR1 and in the NASIM images of \citet{saremi2025}, both as released. Left and middle: fields of $8\arcmin\times8\arcmin$ on the same pixel grid, binned to 1\arcsec\ pixels, each image minus its own sky level, with the same stretch, $\mathrm{arcsinh}(I/30\,\mathrm{nJy\,arcsec^{-2}})$ from $-60$ to $6\times10^4$\,nJy\,arcsec$^{-2}$; the ellipses have semi-major axes of 100\arcsec\ (dashed) and 250\arcsec\ (dotted). Right, upper panels: surface-brightness profiles in elliptical annuli (medians of the pixels outside the union of the source masks of the two images; errors from eight azimuthal sectors), on a scale that is linear within $\pm30$\,nJy\,arcsec$^{-2}$ (grey band) and logarithmic outside; the left scale is in AB mag\,arcsec$^{-2}$. Right, lower panels: ratio of the DR1 to the NASIM profile (black); the same ratio for the stars within 3\arcmin\ of the galaxy (green; 6\arcsec\ apertures); and the flux of the galaxy in the VHS images, on the DR1 scale of the stars, over the NASIM flux in circular apertures of 10--20\arcsec\ radius (diamonds: open, single VHS images; filled, their mean).}
\label{fig:nasim}
\end{figure*}

\noindent\textit{Profiles of IC~2000 and NGC~1494.} Figure~\ref{fig:nasim} compares the images and the surface-brightness profiles of IC~2000 and NGC~1494 in the two reductions, both as released. Inside 50\arcsec\ the ratio of the DR1 to the NASIM profile is 0.88--0.91 in both galaxies and does not depend on the radius: it is a difference of flux scale and not of sky subtraction. The stars within 3\arcmin\ of IC~2000 give the same offset (NASIM$-$DR1\,$=-0.119\pm0.012$\,mag), those around NGC~1494 a smaller one ($-0.048\pm0.007$\,mag). As an independent reference we measured the two galaxies in the six VHS \Ks\ tile images that contain them: relative to the stars within 3\arcmin\ (8\arcsec\ apertures), the flux of the galaxies in circular apertures of 10--20\arcsec\ radius is $1.00\pm0.01$ times that of VHS in DR1 and $1.12\pm0.02$ times in NASIM, so that DR1 keeps the ratio of galaxy to stellar flux of VHS. In the outskirts the DR1 profiles lie above the NASIM ones (beyond 70\arcsec\ in NGC~1494 and 150\arcsec\ in IC~2000): DR1 does not lose outer light with respect to NASIM.

\par\noindent\textit{Summary.} Over the same 0.14\,deg$^2$ the two reductions have the same image quality (FWHM within 0.03\arcsec). DR1 has a uniform zero point, whereas that of NASIM is brighter by 0.02--0.08\,mag in 6\arcsec\ apertures and varies by up to 0.15\,mag within a region. The DR1 positions follow \textit{Gaia} DR3 with $R_{68}=7$--8\,mas, against 71--86\,mas for NASIM; the DR1 5$\sigma$ limit is 0.07--0.35\,mag deeper and its background rms 1.5--2.4 times lower on scales of 30--120\arcsec. The profiles of IC~2000 and NGC~1494 differ by a flux scale that does not depend on the radius (DR1/NASIM\,$=0.88$--0.91); DR1 keeps the ratio of galaxy to stellar flux of VHS and does not lose outer light with respect to NASIM. NASIM was optimised for low surface brightness rather than for compact sources and catalogues; the comparison shows that the sky subtraction of DR1, designed for the latter, does not compromise the extended light either.

\section{Distribution of the depth}
\label{app:depth}
\begin{figure*}[!t]
\centering
\includegraphics[width=\textwidth]{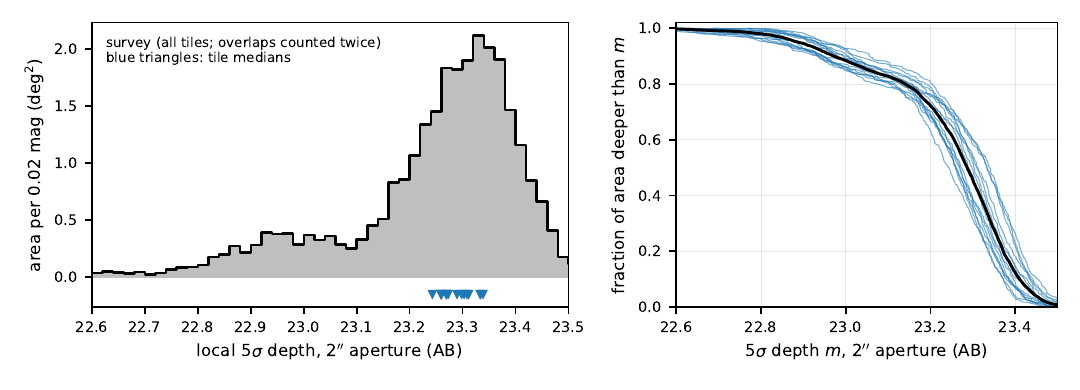}
\caption{Distribution of the local 5$\sigma$ limiting magnitude in 2\arcsec\ apertures (AB), from the cells of $4'\times4'$ (empty apertures, loose source mask). Left: area per 0.02\,mag of the 15 tiles together (grey; the overlaps count twice); the blue triangles mark the median of each tile. Right: fraction of the area deeper than a given limit for the 15 tiles (blue) and for the survey (black).}
\label{fig:depthdist}
\end{figure*}

Figure~\ref{fig:depthdist} shows the distribution of the local 5$\sigma$ depth in the 6358 cells of $4'\times4'$ (the nominal area of the cells, 28.26\,deg$^2$, is larger than the 26.01\,deg$^2$ inside the trims because the edge cells extend beyond them, and the overlaps count twice). The median of the cell values is 23.29 and 90\% of the cells lie between 22.89 and 23.44; the tile medians of the cell values are 23.24 to 23.34. This statistic is 0.02\,mag deeper than the median \texttt{ABMAGLIM} of the tiles quoted above, which pools all the apertures of a tile, and cells with too few empty apertures are not included. Of the cell area, 88\% is deeper than 23.0 and 72\% deeper than 23.2; the tail towards shallower limits contains the low-coverage borders of the tiles.

\section{The catalogue: source density, merging, bright end and columns}
\label{app:cat}
\subsection{Source density across the tile overlaps and in the edge zone}
\label{sec:density}

\begin{figure}[!t]
\centering
\includegraphics[width=\columnwidth]{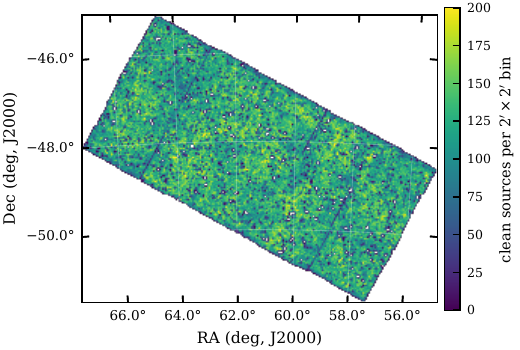}
\caption{Surface density of the clean sample of the merged catalogue in bins of $2'\times2'$, in a tangent-plane projection centred on $(\alpha,\delta)=(61.2^\circ,-48.4^\circ)$ with the axes labelled in right ascension and declination (J2000); the thin dark lines are seams without data between tile columns.}
\label{fig:densmap}
\end{figure}

The merged catalogue is smooth across the overlaps (Fig.~\ref{fig:densmap}). The median source density in 2\arcmin\ bins of the overlap strips, where two tiles cover the position, over that of bins covered by a single tile is 0.97 for all sources and 0.94 for the clean sample. By magnitude, the ratio of the clean sample is between 0.97 and 1.00 for $K_{\rm s}<23$. At 23--24 it is 0.885, and at $K_{\rm s}>24$ it is 0.31, because the overlaps are the shallower borders of both tiles; only 24\% of the strip sources at 23--24 are detected in both tiles. For a sample of homogeneous depth the sources can be selected on the distance to the coverage edge (\texttt{EDGE\_DIST}).

\par\noindent\textit{Completeness in the edge zone.} The noise predicted by the weight map is 1.38--1.46 times that of the interior within 1600 pixels (5\arcmin) of the coverage edge, but the zone is complete to $K_{\rm s}\simeq22$: the ratio of the source density in the edge zone to that of the interior (more than 3000 pixels from the edge), pooled over the 15 tiles, is 1.00--1.04 at $K_{\rm s}=19$--22 (per tile 1.02 in the median). In the 18 pairs of tiles with a common area (the 14 pairs of Sect.~\ref{sec:overlap} and four with smaller overlaps) the counts of the tile nearer to its edge are 0.998\,$\pm$\,0.008 times those of the other tile at $K_{\rm s}=19$--22, and 99.7, 99.3 and 97.6\% of the sources of the latter at $K_{\rm s}=19$--20, 20--21 and 21--22 are detected in the former. Depth is lost only fainter than $K_{\rm s}=22$: the edge-zone density is 10\% lower at 22--23 and 30--43\% lower at 23--24. Galaxy samples selected with \texttt{CLASS\_STAR}\,$<0.9$ alone are 3--10\% low in the edge zone because noisier detections migrate to the point-like class; the morphological selection of Sect.~\ref{sec:sg} avoids this.

\subsection{Merged field catalogue}
\label{sec:merge}
Adjacent tiles overlap, so a source in an overlap is detected in two or more tiles. The 15 tile catalogues are merged into one field catalogue by a mutual-match union. Detections of different tiles that are mutual nearest neighbours within 1\arcsec\ form a group (127\,021 groups, 125\,720 of them pairs), and one row is kept per group, namely the one measured where the local inverse-variance weight of the DR1 weight map (median of the positive pixels of a $5\times5$-pixel box at the windowed position) is the highest. The inverse variance is used rather than the signal-to-noise ratio of the detection, which would select upward noise fluctuations. Detections seen in one tile only are all kept. The merged catalogue has 2\,991\,301 unique sources from the 3\,119\,774 tile detections (128\,473 duplicate rows are removed); \texttt{N\_DET} gives the number of detections merged in a source. The photometry of a matched source is that of the kept tile and is not averaged. The merged catalogue has 83\,129 stars and 2\,908\,172 galaxies, and 2\,513\,742 sources in the clean sample (60\,619 stars and 2\,453\,123 galaxies). Table~\ref{tab:cat} lists the columns. Each source has a unique designation, \texttt{NAME}, of the IAU form \texttt{KEDFS Jhhmmss.ss$\pm$ddmmss.s} built from its windowed J2000 position after the astrometric correction of Appendix~\ref{sec:astrom} (truncated, not rounded; 72\,489 names differ from those of the uncorrected positions); the 333 sources whose short form is shared with another source use one more digit in each coordinate, and 180 sources with the same centroid (SExtractor fragments) get a letter suffix.

\subsection{Bright end of the galaxy counts and star counts}
\label{app:bright}
\par\noindent\textit{Bright end.} The area of 20.3\,deg$^2$ gives much better bright-end statistics than the small deep fields: the counts of Table~\ref{tab:counts} extend to $K_{\rm s}=13.5$ with Poisson errors of 24\% in the bin at 13.5--14 (18 galaxies), 9\% at 14.5--15 (112) and 7\% or less fainter than 15; Fig.~\ref{fig:counts} shows the bins fainter than $K_{\rm s}=14$. COSMOS2020 is shown from $K_{\rm s}=17$ and HUGS and the ISAAC counts from 18, because the area of the deep surveys is too small at brighter magnitudes (the published errors of the HUGS counts are 25\% or larger brighter than 18). The saturation limit of point sources (\texttt{ABMAGSAT}\,=\,14.5--14.8, Sect.~\ref{sec:depth}) is marked: the bins brighter than it contain only unsaturated, extended sources (saturated stars lie in flagged regions and are not in the clean sample), and the photometry brighter than $K_{\rm s}\simeq15$ is not reliable (Sect.~\ref{sec:photq}), so that the bins of Table~\ref{tab:counts} brighter than 15 are indicative. As a check of the bright end we compared the catalogue with the 2MASS Extended Source Catalogue \citep[XSC;][]{jarrett2000}, with its total magnitudes converted to AB with $+1.85$\,mag, and with the galaxies of VHS. Both are counted on the clean area of the survey (20.32\,deg$^2$, Sect.~\ref{sec:area}) and shown in Fig.~\ref{fig:counts}. The clean area contains 384 XSC galaxies with $13.5\leq K_{\rm s}<15.5$, down to about the completeness limit of the XSC ($K_{\rm s,Vega}=13.5$), and the clean galaxy sample of the merged catalogue has 423 in the same range; all 384 have a counterpart in the DR1 catalogue within 5\arcsec, one of them classified as a star, and \texttt{MAG\_AUTO} is 0.02\,mag brighter than the XSC total magnitude in the median (NMAD 0.21\,mag). The 21 XSC galaxies brighter than $K_{\rm s}=13.5$ inside the trim all lie in flagged regions. For VHS we took the galaxies of the DR5 source catalogue \citep{mcmahon2013} from the ESO archive (primary sources with \texttt{MERGEDCLASS}\,=\,1), with their Petrosian magnitudes converted to AB with $+1.827$\,mag and corrected for extinction with the catalogue values. For $15.5\leq K_{\rm s}<18$ the ratio of the VHS counts to those of the clean galaxy sample of the merged catalogue is between 0.93 and 0.99, and for the galaxies in common \texttt{MAG\_AUTO} is brighter than the Petrosian magnitude by 0.09\,mag at $K_{\rm s}=15.5$--16.5 and 0.05\,mag at 17.5--18 in the median. VHS is shown only in this range: brighter than 15.5 its galaxy class is contaminated by stars (its counts exceed those of the XSC by 9\% at 15--15.5 and by a factor of five at 13.5--14), and fainter than 18 its star--galaxy separation departs from ours and the catalogue becomes incomplete.

\par\noindent\textit{Star counts.} Fig.~\ref{fig:counts} also shows the counts of the stars (\texttt{STAR\_FLAG}\,$>0$, $15<K_{\rm s}<20$; Sect.~\ref{sec:sg}) and the prediction of the Besan\c{c}on model of the Galaxy \citep[version 1612;][and references therein]{robin2003,amores2017} for the $16.89$\,deg$^2$ box $l=252.1^\circ$--$260.1^\circ$, $b=-48.7^\circ$ to $-45.6^\circ$ that contains KEDFS, with stars out to 100\,kpc and $K_{\rm s}$ converted from Vega to AB with $+1.827$. %
The clean sample contains the stars only at $K_{\rm s}>16$: the stars brighter than $K_{\rm s,Vega}\simeq14$ ($K_{\rm s}\simeq15.8$ AB) lie at the centre of their own flagged disc (bit 4, Sect.~\ref{sec:issues}), so that the clean sample has 2\% of the stars predicted by the model at $K_{\rm s}=14.5$--15.5 and 41\% at 15.5--16. In the two bins at $15<K_{\rm s}<16$ we therefore count the stars of the sample that ignores that bit ($\texttt{FLAGS}\,\&\,{\sim}3=0$ and \texttt{FLAGMAP\_CEN}\,=\,0 or 4 inside the trim), over its area of 23.89\,deg$^2$ (overlaps counted once); at $K_{\rm s}=16$--18 the counts of this sample and of the clean sample agree within 2\%. %
Our star counts agree with the model within 16\% over $15<K_{\rm s}<20$: the ratio of the two, with the model interpolated at our bin centres, is 1.03 and 1.08 in the two bins at $K_{\rm s}<16$, 1.10--1.16 at 16--18, 0.98--1.03 at 18--19.5 and 1.13 at 19.75. The star counts are not corrected for the completeness of the star selection (Appendix~\ref{sec:locus}).

\subsection{Columns of the catalogue}
\label{app:columns}
Table~\ref{tab:cat} lists the columns of the merged catalogue of Sect.~\ref{sec:mergesum}.

\begin{table*}
\caption{Columns of the merged catalogue (\texttt{SCIENCE.CATALOG}, 105 columns, with the names of the Phase~3 FITS table). The per-tile source lists (\texttt{SCIENCE.SRCTBL}, 107 columns) have the same columns plus \texttt{ID\_DR1\_GROUP} and \texttt{NAME\_DR1}. Every column has a unit (\texttt{TUNIT}), a UCD of the IVOA vocabulary (\texttt{TUCD}) and a description (\texttt{TCOMM}); the complete list is in the release description. Magnitudes are AB on the zero point 28.9 of the DR1 images and are not corrected for Galactic extinction; fluxes are in units of 10\,nJy; undefined values are NaN.}
\label{tab:cat}
\centering\footnotesize
\begin{tabular}{>{\raggedright\arraybackslash}p{6.3cm}>{\raggedright\arraybackslash}p{2.3cm}>{\raggedright\arraybackslash}p{8.4cm}}
\toprule
Column(s) & Unit & Description \\
\midrule
\texttt{NAME}, \texttt{ID\_DR1} & -- & designation \texttt{KEDFS Jhhmmss.ss$\pm$ddmmss.s} (unique); running identifier \\
\texttt{TILE}, \texttt{NUMBER}, \texttt{N\_DET}, \texttt{N\_COVER} & -- & tile and SExtractor number of the kept detection; number of detections merged; number of tiles covering the position \\
\texttt{RAJ2000}, \texttt{DEJ2000}, \texttt{RA\_ISO}, \texttt{DEC\_ISO} & deg & windowed and isophotal centroid (J2000), corrected for detectors 13/14 (Appendix~\ref{sec:astrom}) \\
\texttt{RAJ2000\_RAW}, \texttt{DEJ2000\_RAW}, \texttt{ASTCORR} & deg, -- & windowed position before the correction; correction flag (0, 13, 14) \\
\texttt{X\_IMAGE}, \texttt{Y\_IMAGE}, \texttt{XWIN\_IMAGE}, \texttt{YWIN\_IMAGE} & pix & isophotal and windowed position on the tile image \\
\texttt{MAG\_AUTO}, \texttt{MAG\_ISO} and \texttt{MAGERR\_}$\ast$ & mag & Kron (2.5/3.5) and isophotal magnitudes and errors \\
\texttt{MAG\_APER\_}$d$, \texttt{MAGERR\_APER\_}$d$ & mag & aperture magnitudes, $d = 1$, \texttt{1P5}, 2, 3, 4, 6 (arcsec in diameter) \\
\texttt{MAGERR\_APER\_}$d$\texttt{\_SC}, \texttt{FLUXERR\_APER\_}$d$\texttt{\_SC} & mag, \texttt{10**(-8)Jy} & the SExtractor aperture errors times the factor $K(d)$ of the tile (Sect.~\ref{sec:noise}) \\
\texttt{MAG\_APER2\_PSFCOR}, \texttt{MAGERR\_APER2\_PSFCOR} & mag & 2\arcsec\ magnitude minus the per-tile stellar growth term to 6\arcsec\ (\texttt{PSFC\_<tile>}); not a total magnitude \\
\texttt{FLUX\_AUTO}, \texttt{FLUXERR\_AUTO}, \texttt{FLUX\_MAX}, \texttt{MU\_MAX}, \texttt{BACKGROUND}, \texttt{THRESHOLD} & \texttt{10**(-8)Jy} (\texttt{MU\_MAX}: mag\,arcsec$^{-2}$) & Kron flux and error; peak flux; peak surface brightness; local background and detection threshold \\
\texttt{FWHM\_IMAGE}, \texttt{FWHM\_WORLD}, \texttt{FLUX\_RADIUS\_}$p$, \texttt{A\_IMAGE}, \texttt{B\_IMAGE}, \texttt{THETA\_IMAGE}, \texttt{ELLIPTICITY}, \texttt{KRON\_RADIUS}, \texttt{ISOAREA\_IMAGE} & pix (deg for \texttt{FWHM\_WORLD}, \texttt{THETA\_IMAGE}) & shape parameters (pixels of 0.2\arcsec; $p = 20$, 50, 90\%) \\
\texttt{CLASS\_STAR}, \texttt{STAR\_FLAG}, \texttt{CLASS\_STAR\_BIT}, \texttt{MORPHO\_BIT}, \texttt{DIST\_R50\_SIG}, \texttt{DIST\_FWHM\_SIG}, \texttt{SNR\_WIN} & -- & classifier; star flag and its two bits (Sect.~\ref{sec:sg}); distance to the stellar locus in $\sigma$; windowed signal-to-noise \\
\texttt{FLAGS}, \texttt{FLAGS\_WEIGHT}, \texttt{FLAGMAP\_CEN}, \texttt{FLAGMAP\_ISOFRAC}, \texttt{FLAGMAP\_ISOOR}, \texttt{IN\_TRIM}, \texttt{CLEAN} & -- & SExtractor flags; flag-map value at the centroid, flagged fraction and OR of the bits over the isophote; inside the trim; clean sample. \texttt{MASK\_RULE}, \texttt{MASK\_HAND}: superseded by \texttt{FLAGMAP\_}$\ast$ \\
\texttt{NOBS}, \texttt{EDGE\_DIST}, \texttt{DIST\_}\{\texttt{XLOW,XHIGH,YLOW,YHIGH}\}\texttt{\_PX} & pix (not \texttt{NOBS}) & number of OB stacks at the position; distance to the coverage edge of the tile \\
\texttt{GAIA\_}$\ast$, \texttt{VHS\_}$\ast$, \texttt{TM\_}$\ast$, \texttt{BRIGHT\_}$\ast$ & arcsec, mag & matches (1\arcsec) to Gaia DR3, VHS DR5 and 2MASS (flag, separation, Vega magnitudes, quality); nearest bright star \\
\texttt{MAGZERO}, \texttt{EBV\_SFD}, \texttt{A\_KS} & mag & zero point of the images (28.9); $E(B-V)$ of \citet{schlegel1998} and $A_{K_{\rm s}}$ (not applied) \\
\texttt{ID\_DR1\_GROUP}, \texttt{NAME\_DR1} (source lists) & -- & identifier and designation of the merged-catalogue source of the detection \\
\bottomrule
\end{tabular}
\end{table*}
\end{appendix}

\end{document}